\documentclass{aa}
\usepackage{comment}
\usepackage{graphicx}
\usepackage{xspace}
\usepackage{ulem}
\usepackage{txfonts}
\usepackage{hyperref}
\usepackage{float}
\hypersetup{
    colorlinks=true,
    linkcolor=red,
    urlcolor=magenta,
}

\def\deg{\ensuremath{^\circ}}

\providecommand{\mas}{\ensuremath{\textrm{mas}}}

\providecommand{\deg}{\ensuremath{^\circ}}

\newcommand{\sersic}{S\'ersic\xspace}
\newcommand{\gaia}{\textit{Gaia}\xspace}
\newcommand{\orcit}[1]{\protect\href{https://orcid.org/#1}{\protect\includegraphics[width=8pt]{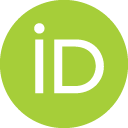}}}
\begin{document}

\title{\gaia Data Release 4}
\subtitle{Surface brightness profiles of galaxies and the host galaxies of quasars}

\author{
C. Ducourant\orcit{0000-0003-4843-8979}\inst{1}\thanks{Corresponding author: C. Ducourant, e-mail: christine.ducourant@u-bordeaux.fr},
L. Galluccio\orcit{0000-0002-8541-0476}\inst{2,3},
R. Teixeira\orcit{0000-0002-6806-6626}\inst{4},
J.-F. Le Campion\inst{1},
I. Oreshina-slezak\orcit{0009-0000-7874-8551}\inst{2},
A. Krone-Martins\orcit{0000-0002-2308-6623}\inst{5,6},
L. Delchambre\orcit{0000-0003-2559-408X}\inst{7},
E. Slezak\inst{2},
J. Braine\orcit{0000-0003-1740-1284}\inst{1},
F. Mignard\inst{2},
W. Roux\orcit{0000-0002-7816-1950}\inst{8}, 
A. Barbier\inst{8}, 
D. Mohamed\inst{9},
A. Couanon\inst{10},
G. Gracia-Abril\orcit{0009-0002-3537-2982}\inst{11,12},
J. Portell\orcit{0000-0002-8886-8925}\inst{13},
D. Teyssier\orcit{0000-0002-6261-5292}\inst{12}
}
\institute{
    Laboratoire d'Astrophysique de Bordeaux, Univ. Bordeaux, CNRS, B18N, all{\'e}e Geoffroy Saint-Hilaire, 33615 Pessac, France
\and         
    Université Côte d’Azur, Observatoire de la Côte d’Azur, CNRS, Laboratoire Lagrange, Bd de l’Observatoire, CS 34229, 06304 Nice Cedex 4, France.
\and INAF - Osservatorio Astronomico di Roma, via Frascati 33, I-00078 Monteporzio Catone (Roma), Italy
\and
    Instituto de Astronomia, Geof\'isica e Ci\^encias Atmosf\'ericas, Universidade de S\~{a}o Paulo, Rua do Mat\~{a}o, 1226, Cidade Universit\'aria, 05508-          900 S\~{a}o Paulo, SP, Brazil
\and
    CENTRA, Faculdade de Ci\^encias, Universidade de Lisboa, Ed. C8, Campo Grande, 1749-016 Lisboa, Portugal
\and
    Donald Bren School of Information and Computer Sciences, University of California, Irvine, CA 92697, USA
\and 
    FNRS, Institut d’Astronomie et d’Astrophysique, Université Libre de Bruxelles, boulevard du Triomphe, 1050 Bruxelles, Belgium
\and 
    CNES Centre Spatial de Toulouse, 18 avenue Edouard Belin, 31401 Toulouse Cedex 9, France
\and 
    SII for CNES Centre Spatial de Toulouse, 18 avenue Edouard Belin, 31401 Toulouse Cedex 9, France
\and 
    Thales Services for CNES Centre Spatial de Toulouse, 18 avenue Edouard Belin, 31401 Toulouse Cedex 9, France
\and 
    Astronomisches Rechen-Institut, Zentrum für Astronomie der Universität Heidelberg, Mönchhofstr. 12-14, 69120 Heidelberg, Germany
\and
    Gaia DPAC Project Office, European Space Agency (ESA), European Space Astronomy Centre (ESAC), Camino bajo del Castillo, s/n, Urbanizacion Villafranca del Castillo, Villanueva de la Cañada, 28692 Madrid, Spain
\and
    Institut de Ciències del Cosmos (ICCUB), Universitat de Barcelona
(IEEC-UB), Martí i Franquès 1, 08028 Barcelona, Spain.
}

\date{accepted 04/11/2026}
\abstract{We present the \gaia DPAC CU4 surface brightness profile pipeline, developed to analyse the morphology of nearby galaxies ($z<0.45$) and to detect and measure the host galaxies of quasars. The input source catalogues were built from compiled quasar catalogues and from a machine-learning analysis of \gaia DR3 combined with WISE data for galaxies. Only sources with sufficient observational coverage and, for quasars, evidence of spatial extension were retained.
The pipeline analysed the first five years of \gaia observations using a Bayesian forward-modelling approach without point spread function convolution. Quasars were fitted with a two-component model that included a central source and a \sersic host galaxy, while galaxies were analysed with three surface brightness profiles.
The pipeline identified and measured 167\,880 host galaxies of quasars at low redshifts (z < 0.4) and 3\,412\,904 galaxies from the local Universe (z peak = 0.12). Most sources are compact, with effective radii below 2\arcsec, and are likely to be ellipticals, with typical effective radii peaking at $\sim 4$ kpc and ranging from 1 to 10 kpc. The de Vaucouleurs profile converged for all galaxies; 84\% of them could also be fit with a free \sersic profile and 78\% with a bulge plus disc decomposition. These results constitute the first all-sky, space-based catalogue of surface brightness profiles of galaxies and the host galaxies of quasars derived from \gaia data.}

\titlerunning{Surface brightness profiles of extragalactic sources in  {\it Gaia} DR4}
\authorrunning{C. Ducourant et al.}
\maketitle
\section{Introduction}\label{intro}

Quasars play a central role in defining the \gaia Celestial Reference Frame (CRF), which is aligned with the ICRF3 through several thousand radio-loud quasars \citep{2018AJ....155..229F, 2023PrA....41..198J}. However, angular offsets of up to $\sim10$ mas between optical and radio positions, potentially linked to active galactic nucleus (AGN) activity, dual AGN systems, or recoiling black holes, remain an active field of research \citep{2018Skipper, 2019Suh}. 

More generally, the morphology of galaxies in the local Universe ($z < 0.5$) provides a powerful diagnostic of their formation and evolutionary history. At these redshifts, the angular resolution achieved by current facilities such as \gaia enables the structural components of galaxies — bulges, discs, and bars — to be resolved and decomposed, allowing direct comparisons with cosmological simulations such as IllustrisTNG \citep{2018MNRAS.475..676S} or EAGLE \citep{2015MNRAS.446..521S}. Spatially resolving quasar host galaxies at low redshifts also offers a unique opportunity to investigate the mechanisms triggering nuclear activity and to probe the co-evolution of supermassive black holes and their hosts. In addition, the large number of nearby galaxies accessible with \gaia makes the local Universe an ideal benchmark for calibrating morphological analysis tools, including machine-learning classifiers, which will be increasingly applied to forthcoming wide-field surveys such as \textit{Euclid} \citep{2025A&A...697A...1E} and the \textit{Vera C. Rubin} Observatory \citep{2019ApJ...873..111I}.

Although stellar sources are its primary science targets, \gaia \citep{2016Prusti} also systematically observes compact extragalactic sources such as quasars and galaxies,. This has yielded the first all-sky, space-based catalogues of extragalactic objects in optical wavelengths at an angular resolution of $180$ $\mas$. As described in \cite{2016Prusti}, the onboard video processing algorithm filters out most extended disc-like galaxies \citep{2014deSouza, 2015deBruijne}, favouring compact and bulge-dominated systems. Over the course of the nominal mission, completed on 20 January 2020, approximately 140 observations per source were collected at a wide range of scan angles. These repeated 1D observations can be combined to recover 2D morphological information, which is extracted by the Coordination Unit 4 (CU4) surface brightness profile pipeline through direct profile modelling.

The first large-scale results from the CU4 surface brightness profile pipeline were released as part of \gaia Data Release 3 (DR3; \citealt{EDR3-DPACP-130}), based on 34 months of observations collected between July 2014 and May 2017. Surface brightness profile fits were obtained for a significant sample of extragalactic sources. These products, together with redshift estimates, variability indicators, and classifications from several \textit{Gaia} processing modules (CU3 \textit{Gaia}-CRF3, CU7 variability, CU8 discrete source classifier, quasar classifier, unresolved galaxy classifier, and outlier analysis), are provided in the {qso\_candidates} and {galaxy\_candidates} tables \citep{2023A&A...674A..41G}. The methodology, validation procedures, and limitations of the DR3 analysis are presented in \cite{DR3-DPACP-153}.

\gaia Data Release 4 (DR4), based on observations collected during the full nominal mission from 5 August 2014 to 20 January 2020, significantly extends the extragalactic content of DR3. The longer temporal baseline and increased number of scan-angle observations substantially improve the reconstruction of galaxy morphologies and the robustness of surface brightness profile fitting. 

This paper presents the new CU4 surface brightness profile analysis pipeline and its associated catalogues. The paper is organised as follows: Section~\ref{data} describes the main features of the \gaia data; Sect.~\ref{lists} presents the construction of the source lists; Sect.~\ref{fitting} details the profile-fitting procedure; Sect.~\ref{postproc} introduces the flagging and post-processing steps; Sects.~\ref{results} and \ref{DR3} discuss the results and their validation; Sect.~\ref{catalogue} describes the released data products; and Sect.~\ref{conclusion} summarises the main conclusions.
\section{\textit{Gaia} data}\label{data}
\subsection{Characteristics}
The observations processed by the CU4 surface brightness profile pipeline for quasar and galaxy candidates analysis were acquired from 5 August 2014 to 20 January 2020 and represent a total of $\sim$450 million transits over the sources. Observations suspected of containing corrupted signals were removed from these data. These include observations affected by gaps in the observing sequence, the period before the first decontamination event, and basic-angle instabilities \citep{2016Prusti, 2021gdr3.reptE...1D}.

The vast majority of extragalactic sources considered here are faint (G > 16 mag). 
The characteristics of the observation windows for these objects are: (a) the astrometric fields (AFs) 1–9, which use 1D windows of 6 along scan (AL) $\times$ 1 across scan (AC) samples in AF1 and 12 AL $\times$ 1 AC samples in AF2–9, covering 707 mas $\times$ 2\,121 mas with sample sizes of 59 mas $\times$ 2\,121 mas; and (b) the Sky Mapper (SM), which uses 2D windows of 20 AL $\times$ 3 AC samples, covering 4715 mas $\times$ 2\,121 mas with sample sizes of 236 mas $\times$ 707 mas. The samples are obtained through different binning combinations of the original \textit{Gaia} pixels (59 mas $\times$ 177 mas).

The AF windows allow accurate modelling of the central part of the objects, while the lower-resolution SM windows provide information on the wings of the profile. Consequently, the surface-brightness profile fits are expected to be most reliable in the central regions, whereas the outer parts are largely extrapolated. Further details are provided in \cite{DR3-DPACP-153}.

\subsection{Flux correction and filtering}\label{ssection:fluxcorr}
\begin{figure}
    \centering
    \includegraphics[width=0.5\textwidth]{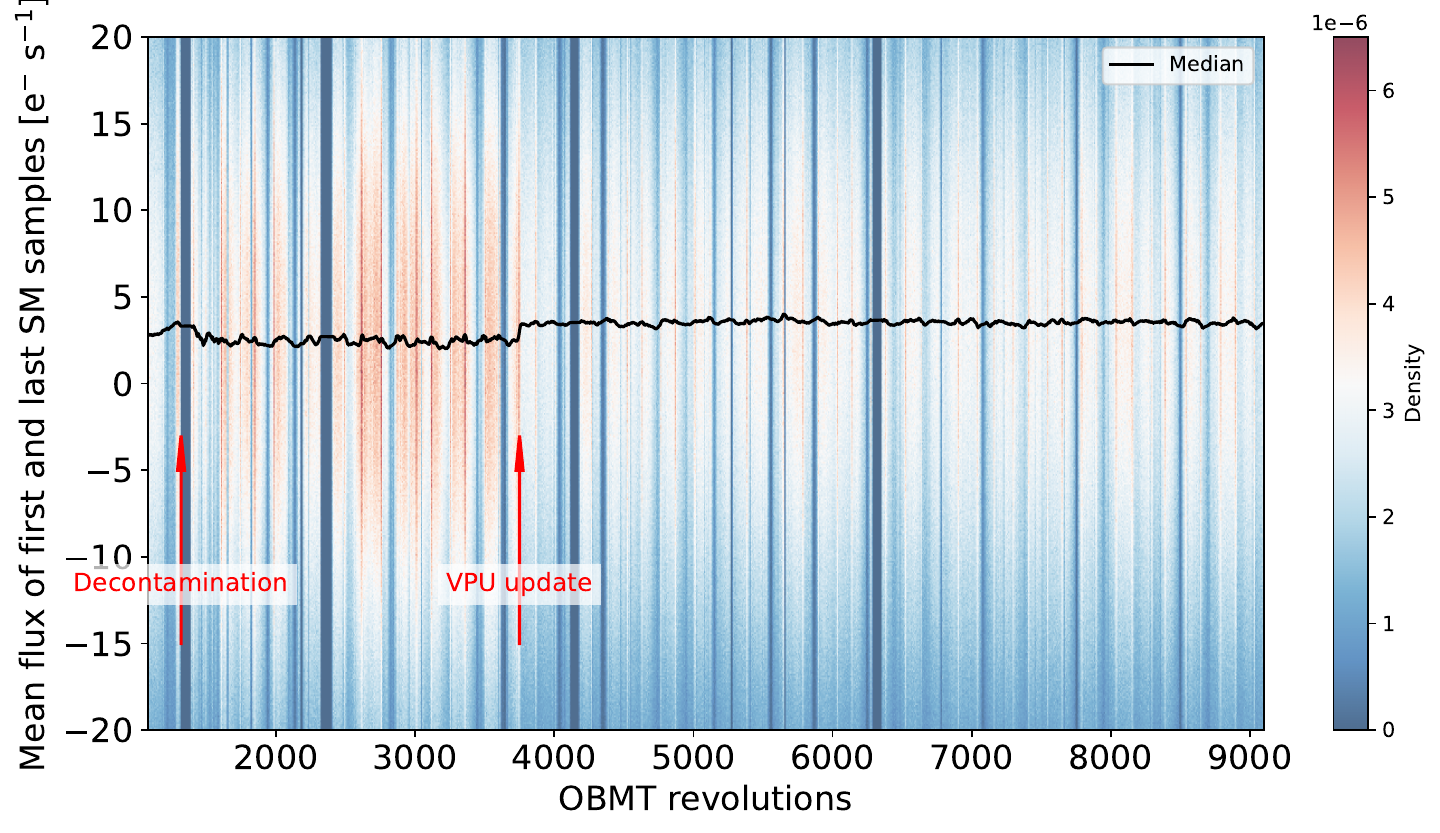} 
    \label{ObmtRevSM}
    \caption{Mean flux of the first and last SM window samples as a function of OBMT revolutions for the quasar observations. The black line is the computed rolling median. The red arrows indicate two events: the first decontamination phase and the VPU parameters update. }
\end{figure}

In \gaia DR3, a slight discrepancy was observed between the average flux of point-like objects (distant quasars) in the AF and in the SM windows, which might be interpreted as a galaxy disc by our pipeline. To understand and measure the correction to apply, we first supposed that the first and last samples of the SM window should have, on average, a flux value close to 0 e-/s.

\begin{figure}
    \centering
    \includegraphics[width=0.5\textwidth]{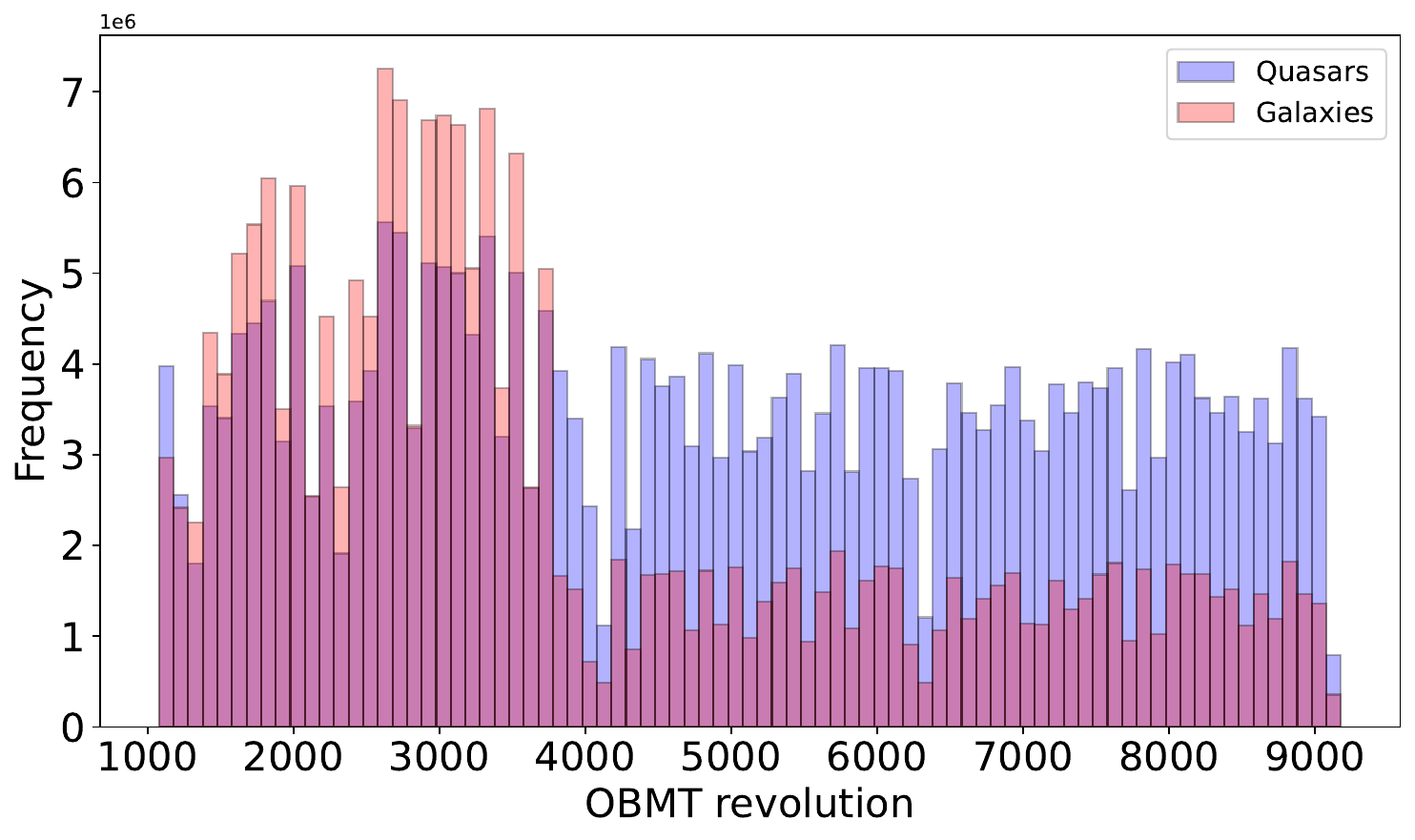} 
    \label{GalQsoEpoch}
    \caption{Distribution of the number of epoch transits with the OBMT revolution. One can see the drastic drop in the number of transits per OBMT revolution that occurs at around 3750 revolutions. }
\end{figure}

\begin{figure*}
    \centering
    \includegraphics[width=\textwidth]{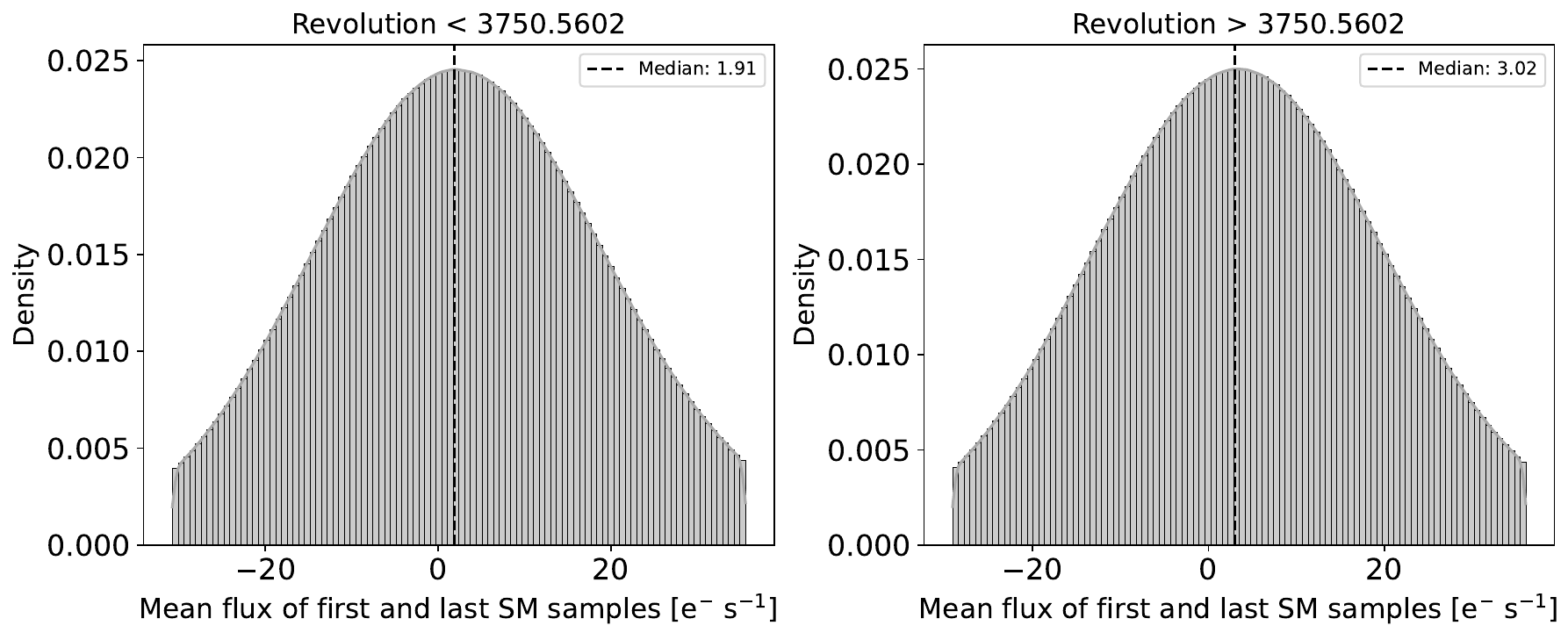} 
    \label{smBord}
    \caption{Distribution of the mean flux of the first and last SM window samples for revolutions below (\textit{left}) and above (\textit{right}) 3750.5602 for the quasar observations. A kernel density estimation has been fitted in grey, and the vertical dashed line corresponds to the median value.}
\end{figure*}

We computed the mean value of the flux of these two samples for all SM transits of the distant quasars. Figure \ref{ObmtRevSM} depicts the value of this mean flux with the onboard mission time (OBMT) revolutions (one revolution every six hours), and a rolling median has been computed, after a $\sigma$-clipping filtering based on the median absolute deviation. In Fig. \ref{ObmtRevSM}, one can identify three phases of this median: 
\begin{itemize}
\item Before the first decontamination phase that occurred at $\sim$1317$^{th}$ revolution. All these data were removed from the processing based on their low quality \citep{2016Prusti}. 
\item Before the OBMT revolution date 3750.5602, which corresponds to the update of the Video Processing Unit (VPU) parameter that occurred during the transition between Data Segment 2 and Data Segment 3, whose aim was to decrease the contaminant rate. The side effect of this update results in a drastic drop in the observation rate for the extended sources (see Fig. \ref{GalQsoEpoch}). 
\item After the OBMT revolution date, 3750.5602. 
\end{itemize}
Two corrections have to be applied to the data, one for the second phase and one for the third phase. To estimate these, we computed, for each source, the mean of the first and last flux samples, and then took the median of these mean values for each one the two phases, i.e before and after the OBMT transition (see Fig. \ref{smBord}).

For \gaia DR4, SM fluxes were therefore corrected to match the AF flux scale, resulting in a flux correction of each SM sample. For quasars, a constant offset was subtracted from each SM sample: 1.91 e$^{-}$/s before OBMT revolution date=3750.5602, and 3.02 e$^{-}$/s thereafter. For galaxies, a similar constant offset was subtracted from each SM sample: 2.04 e$^{-}$/s before OBMT revolution date=3750.5602 and 3.13 e$^{-}$/s thereafter. Based on a thorough analysis of the data, it has been decided that values outside the range [-30; 10\,000] e$^{-}$/s for AF and [-50; 10\,000] e$^{-}$/s for SM have to be discarded, to avoid analysing low S/N or saturated data, as well as windows with asymmetric behaviour.

\subsection{Pre-treatment of the observed windows}\label{pre-treatment}
To improve the signal-to-noise ratio in AF data, the nine AF windows per transit are combined into a single ‘median-AF’ window, used only for the initial fitting step. The final fit uses individual, non-re-centred windows. Cubic spline interpolation is applied to each AF1-9 window, creating resampled ‘synthetic AF1-9’ windows (144 pixels AL $\times$ 1 pixel AC, pixel size = 4.91 mas $\times$ 2\,121 mas for G > 16 mag). The resampled windows are then re-centred using local plane coordinates (LPCs; \citealt{LL:LL-061}). From time to time, the maximum of the flux is not perfectly centred in the windows. Based on empirical tests (three sigma clipping), windows with a position difference > 14.7 mas (quasars) or > 68.7 mas (galaxies) are discarded. The median of the nine windows is then computed and re-binned into a 12-sample window matching standard AF2-9 dimensions. An iterative sigma clipping is applied to all median-AF samples of all transits of each source. Central samples use $4\sigma$ clipping because these samples are more critical for the fit, so we eliminated only the extreme outliers; others use $3\sigma$. Windows with too many eliminated samples (especially central ones) are discarded.

The SM windows are 2D with 20 (AL) $\times$ 3 (AC) samples and processed as follows: the three rows of AC samples are binned into a single row, creating a 1D window of 20 (AL) $\times$ 1 (AC) samples with improved signal-to-noise. 

Then, a cubic spline interpolation is applied, producing resampled SM windows (240 pixels AL $\times$ 1 pixel AC, pixel size = 19.6 mas $\times$ 2\,121 mas for G > 13 mag). These windows are re-centred using the LPCs. Windows with a position of maximum flux difference > 126 mas (for both quasars and galaxies) are discarded using the same approach as for AFs windows.

And finally, the resampled and re-centred windows are re-binned into 1D windows of 20 (AL) $\times$ 1 (AC) samples, matching the original SM dimensions in the (AL) direction. An iterative sigma clipping is applied to the re-binned SM samples of all transits of each object, following the same rules as for median-AF windows.

\section{Input lists of extragalactic sources}\label{lists}
The input lists of galaxies and quasars to be analysed were assembled far before the analysis, following the Data Processing and Analysis Consortium (DPAC) constraints of processing cycles: the quasar input list was established in May 2024 and the galaxy input list in August 2024.

\subsection{Input list of galaxies}
The input list of galaxy candidates was compiled by 
Krone-Martins, A. (2022, private communication). The underlying approach relies on a fully unsupervised heuristic framework built around a stochastic iterative scheme tailored to the star--galaxy separation problem. At each iteration, data points are drawn through random sampling, while the dimensions of the data space to be explored are also chosen stochastically. A hierarchical density-based clustering algorithm (HDBSCAN) is then applied, and the resulting unsupervised solution is used to train a radial basis function support vector machine with automatically tuned hyperparameters, yielding an optimised supervised classifier. The analysis primarily draws on \gaia DR3 data, supplemented by the AllWISE reduction of the WISE survey \citep{2013Cutri}. The performance of the classifier has been improved by applying a selection in parameter space based on \gaia DR3 results. Finally, only the objects classified as a galaxy with a score larger than 98\% were selected. The resulting list contains 6\,622\,629 galaxy candidates. The full list is available in the table \texttt{galaxy\_morphology\_input\_list}  (see \citealt{2026gdr4.reptE...13D}) of the \gaia archive.

\begin{figure}
    \centering
    \includegraphics[width=0.5\textwidth]{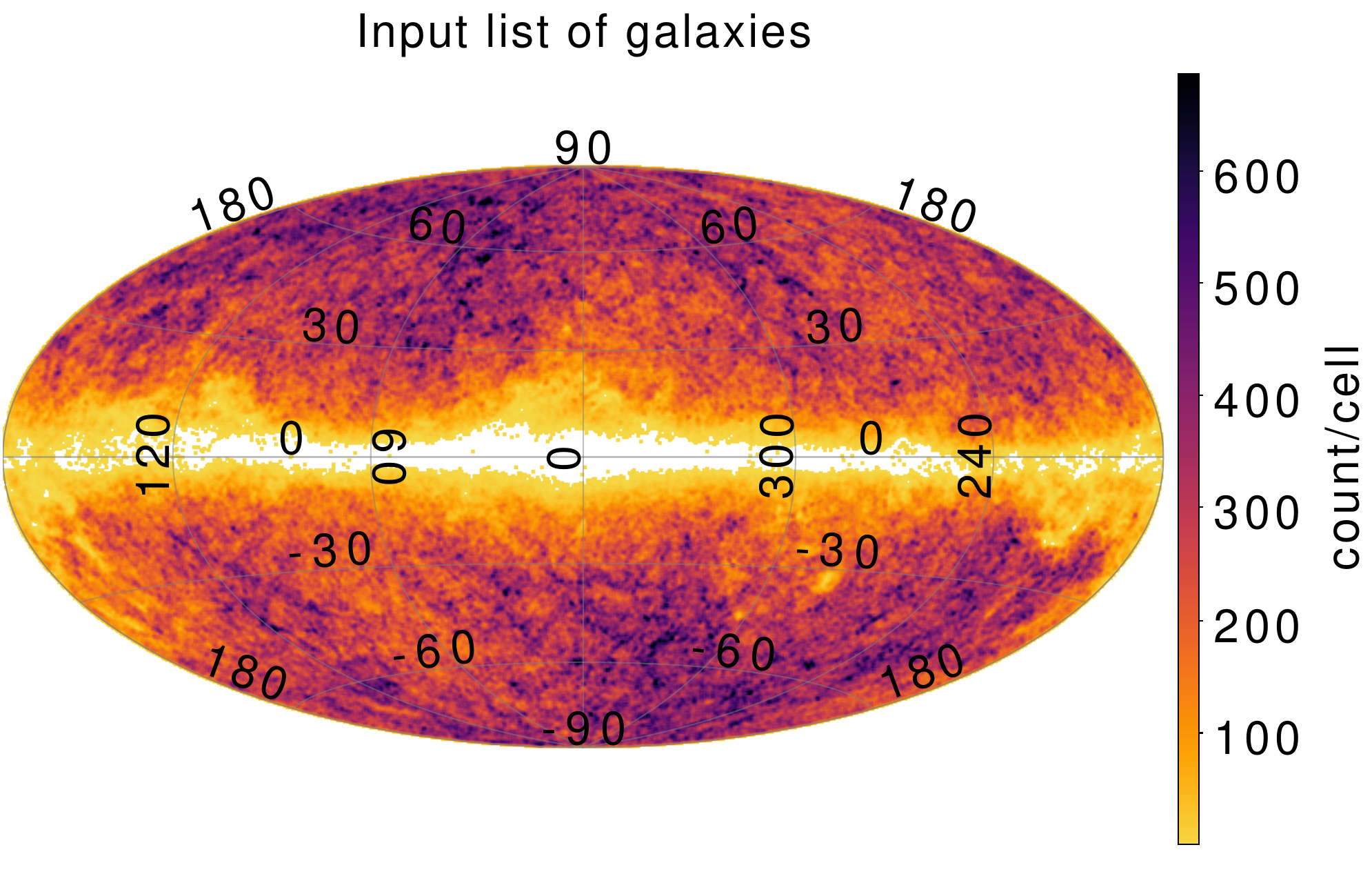} 
    \includegraphics[width=0.5\textwidth]{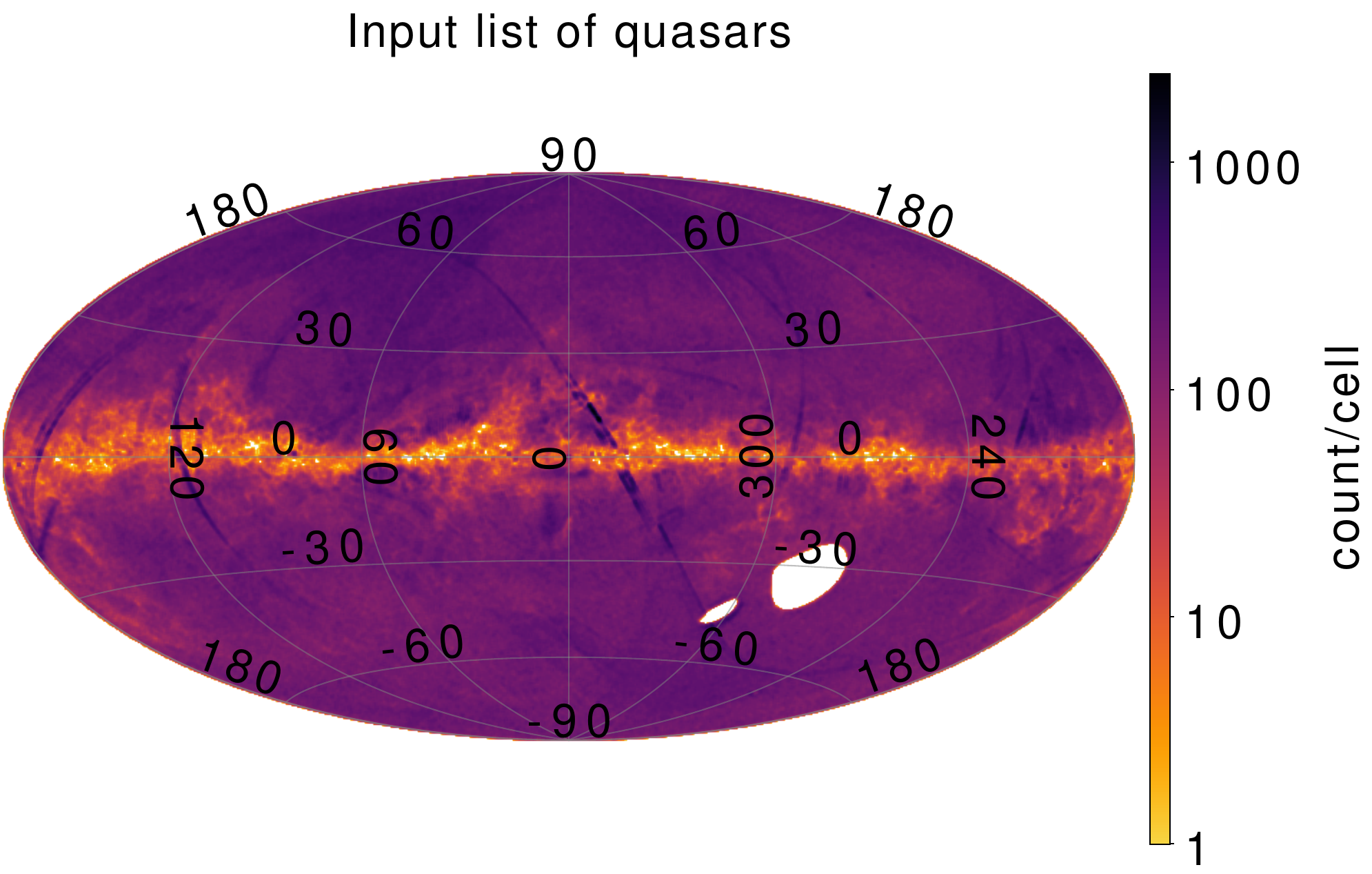} 
    \label{input_lb}
    \caption{Sky distribution in galactic coordinates of the galaxy (\textit{top}) and quasar (\textit{bottom}) candidates in the input lists. The colour scale is logarithmic for quasars. The cells are $\sim 0.2$ deg$^2$.}
\end{figure}

Figure~\ref{input_lb} shows how the galaxies (top) are distributed on the sky, with a mostly empty Galactic plane, no over-density in the direction of the Magellanic Clouds and large structures related to the large-scale distribution of galaxies in the local Universe. All these characteristics indicate that this input list is quite pure and contains few contaminating sources.

\subsection{Input list of quasars}\label{qso_input}
The input list of quasar candidates was assembled by merging several major reference catalogues: the AllWISE C75 and R90 catalogues \citep{2018Assef}, the Dark Energy Spectroscopic Instrument (DESI) Early Data Release \citep{2023ApJ...944..107C}, the catalogue of AGNs derived from the \textit{Gaia}–unWISE cross-match \citep{2019MNRAS.489.4741S}, multiple successive releases of Milliquas (versions 6.4 through 8.0; \citealt{2015PASA...32...10F,2023OJAp....6E..49F}), the Quaia catalogue \citep{2024ApJ...964...69S}, the VST (VLT Survey Telescope) ATLAS quasar survey \citep{2024MNRAS.535.2092E}, and a quasar selection from the DESI Early Data Release \citep{2023RNAAS...7..190W}. In addition, a set of quasar candidates was compiled from the positional cross-match between \gaia DR3 and the 18 external catalogues underlying the construction of \textit{Gaia}-CRF3 \citep{2022A&A...667A.148G}, before any filtering step. The final catalogue contains 4\,580\,317 sources. 

The bottom panel of Fig. \ref{input_lb} shows the projected sky distribution of the quasar candidates, which is quite similar to that of the galaxies, except that the Magellanic Clouds are excluded. Some imprints of the original catalogues are also visible. The heterogeneities observed in this figure originate from the input catalogues rather than from our matching with \textit{Gaia} sources, mainly Milliquas, which is a compilation of the literature with no controlled selection function. SDSS also contributes significantly, as its footprint and depth imprint a strongly non-uniform source density, especially between the northern and southern sky and towards low Galactic latitudes. For each source,  the catalogue from which it was selected is recorded in the \texttt{qso\_morphology\_input\_list} table.

This input list of quasar candidates is not a clean sample because it merges several catalogues including photometrically selected catalogues (AllWISE C75 and R90, \textit{Gaia}–unWISE, Quaia). The contaminants are mainly galaxies scattered into the AGN selection regions, and stars, particularly at low Galactic latitudes where crowding degrades the photometry.

\subsection{Source filtering}\label{filtering}
Not all sources in these input lists are suitable for surface-brightness analysis. Only sufficiently observed sources with adequate surface coverage can be successfully analysed by our pipelines. Therefore, the input lists were filtered by requiring a minimum of 20 transits and at least 80\% surface coverage under a range of transit angles.

The quasars analysed in \gaia\ DR3 \citep{DR3-DPACP-153} appeared, in 93\% of the cases, to be point-like, with no detectable host galaxy. This result was expected because quasars are usually so distant that the projected angular size of their host galaxy falls below \textit{Gaia}’s resolving capabilities, except for the nearest ones.

\begin{figure}
   \includegraphics[width=0.48\textwidth]{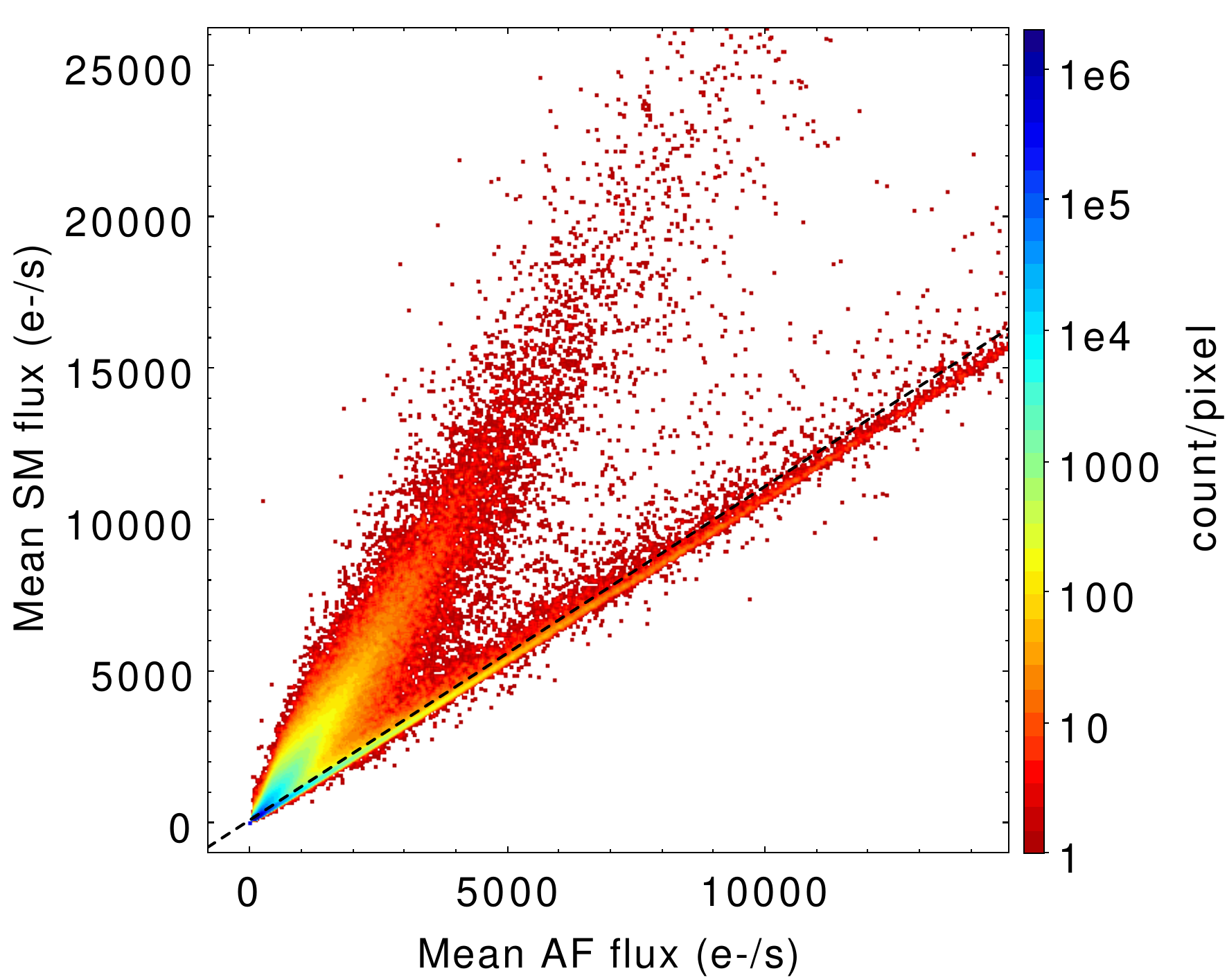}
    \label{qso_afsm}
    \caption {Comparison of the mean integrated fluxes of the quasars in the AF windows and the SM windows over all transits. The dashed line indicates the limit $\overline{flux_{SM}}$ $< $1.1 $\times \overline{flux_{AF}}$+150  that isolates point-like objects (lower part) unsuited for host galaxy analysis.}
\end{figure}

To reduce the processing time of the quasar pipeline, the input list was also filtered to reject sources showing no clear evidence of spatial extension. This filtering is performed by comparing the mean collected flux in the SM window ($\overline{flux_{SM}}$) with that measured in the AF windows ($\overline{flux_{AF}}$) as shown in Fig. \ref{qso_afsm}. Since the collecting surface of the SM window is 6.7 times larger than that of the AF(2--9) windows, an extended object is expected to exhibit a larger flux in SM than in AF.

Several additional statistical indicators can also be used to investigate the spatial extension of a source: the mean position of the flux distribution in each AF window, the standard deviation around this mean position, and finally the mean, over all transits, of the second moments in position ($\overline{\sigma_{Pos_{AF}}}$, $\overline{\sigma_{Pos_{SM}}}$), which are indicators of the spatial extension of the sources. 

To filter out the point-like sources, we applied the following empirically determined conditions: 
\begin{subequations}
 \label{eq1}
\begin{align}
   &\overline{flux_{SM}} < 1.1  \times \overline{flux_{AF}} + 150 \label{eq:flux} \\
&\overline{\sigma_{Pos_{SM}}} < 15.8 - 7 \times \overline{\sigma_{Pos_{AF.}}}. \label{eq:pos}
 \end{align}
\end{subequations}

For galaxies, filtering based on the number of transits and surface coverage excludes 48\% of the sources from the analysis, mainly because galaxies are faint (see Figs.~\ref{GalQsoEpoch} and~\ref{prop}) and diffuse. This filtering leaves a list of 3\,412\,904 galaxy candidates for analysis. 

In the case of quasars, filtering by transit number and surface coverage only marginally reduces the sample. However, the most significant reduction arises from the selection based on angular extension, leaving only 350\,108 (15\%) quasar candidates, as shown in Fig. \ref{qso_afsm}. We observe that the quasars are concentrated in two distinct regions: one along the diagonal with point-like sources with equal flux in both the AFs and the SM detectors, and where most sources are located. Additionally, there is a second region in this figure containing sources with lower flux in the AFs and higher in the SM, resulting from their spatial extension, which is truncated in the AFs detectors. Host galaxies will be searched for around these sources.

\subsection{Properties}\label{properties}
\begin{figure*}[ht]
\centerline{
   \includegraphics[width=0.98\textwidth,height=0.8\textheight]{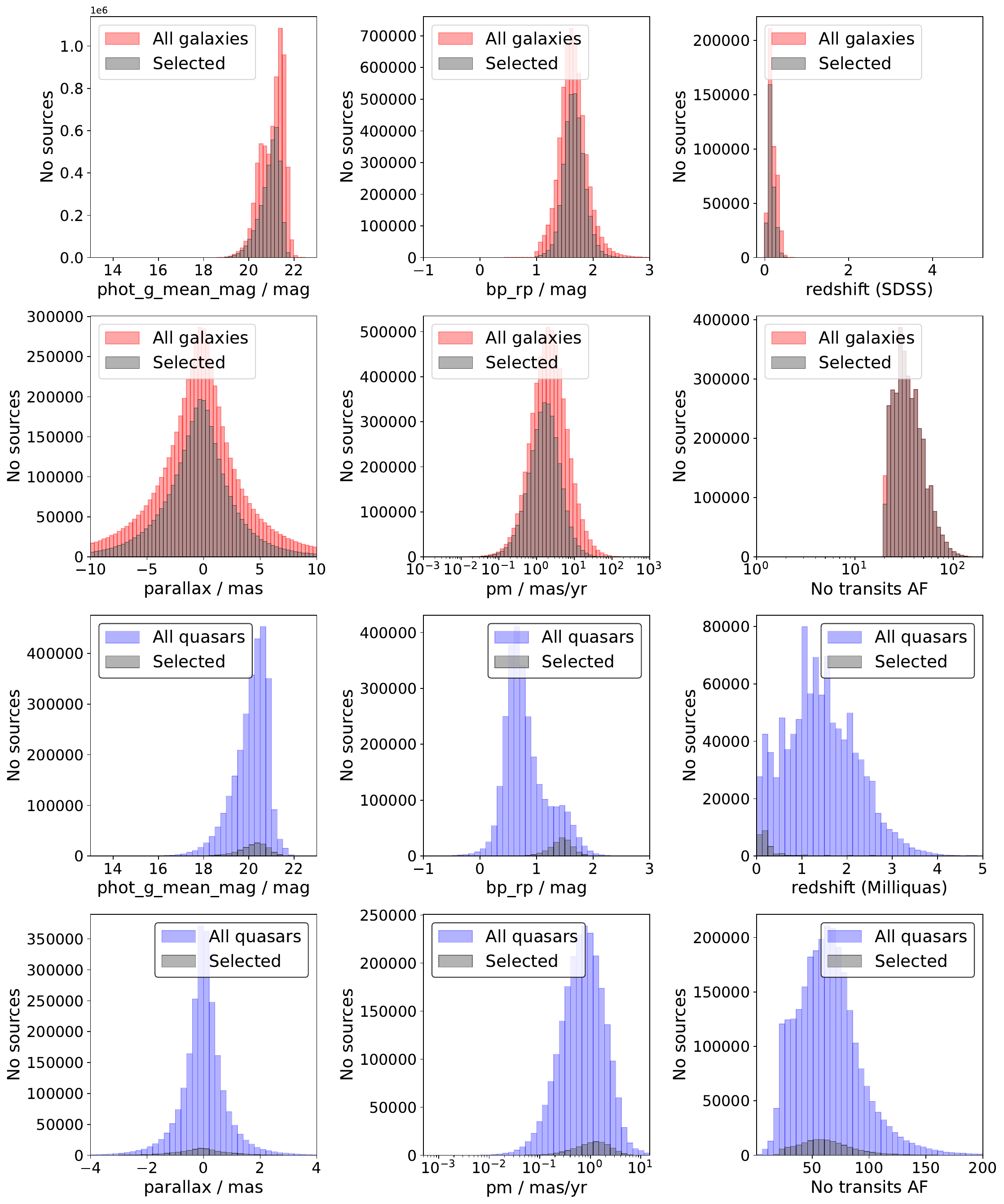}
   }
    \label{prop}
   \caption {Photometric properties, redshifts, astrometric properties, and numbers of transits of quasars (in blue) and galaxies (in red) from the input lists and the selected sources to be analysed by the pipeline.}
\end{figure*}

Figure \ref{prop} presents the main astrometric and photometric properties of the quasars and galaxy candidates from the input lists and of the sources that satisfy the selection criteria described above, namely a sufficient number of transits and surface coverage and, in the case of quasars, evidence of spatial extension (Sect. \ref{filtering}). The redshift distributions of the quasars (third row, right) and of the galaxies (top row, right) present the spectroscopic redshifts found in the Milliquas catalogue \citep{2023OJAp....6E..49F} for quasars and in the SDSS DR18 catalogue \citep{2023ApJS..267...44A} for galaxies.

The galaxy sample is globally about one magnitude fainter than the quasar sample. This difference arises because \gaia measures magnitudes within its point spread function (PSF), an approach that is not well suited to extended sources such as galaxies.

Globally, the full galaxy sample and the selected subsample exhibit similar parameter distributions, with a magnitude peak around $\sim$21.4 mag, a BP$-$RP colour peaking at 1.6 mag, a redshift distribution peaking near 0.124 and extending up to 0.5, astrometric parallaxes reaching up to 30 mas, and proper motions up to 100 mas/yr. 
The latter two values likely reflect the impact of the galaxies’ extended structure on the astrometric measurements.

The situation is different for quasars. The required signs of spatial extension (Sect.~\ref{filtering}) in the selection choose objects that are both redder and significantly closer than the full sample of quasars. These trends are expected: the presence of a host galaxy affects the observed colour, and such host galaxies can only be resolved by \textit{Gaia} for nearby quasars ($z < 0.5$), whereas the full quasar sample extends up to $z \sim 5$.

Galaxies reach parallaxes of up to 30 mas and proper motions of up to 100 mas/yr. In comparison, quasars show significantly better astrometric performance, with parallaxes reaching only up to 4 mas and proper motions up to $\sim$15 mas/yr. This difference can be explained by the fact that quasar astrometry is primarily driven by measurements of the bright, central point-like nucleus, while for galaxies, the entire extended structure contributes to the astrometric signal. Nevertheless, quasars should have null parallaxes and proper motions; the values observed reflect the impact of the host galaxy extended structure on the astrometric measurements, which lead to spurious, non-zero values.

The number of valid transits also differs between the two samples, peaking around 50 for galaxies and around 70 for quasars. This is indicated in Fig. \ref{GalQsoEpoch}, and is the result of the change in the Video Processing Unit parameters that occurred at OBMT=3750 revolutions. The selection (Sect.~\ref{filtering}) has no impact on the number of transits of both quasars and galaxies, which remain the same for the input lists and the selected samples. 

\section{Fitting surface brightness profiles }\label{fitting}

The principle of fitting light profiles to the observations for \gaia DR4 is similar to that used for DR3, but has evolved slightly to improve the quality and reliability of the solutions. It relies on a forward model designed to reproduce the observed windows as closely as possible. As in DR3, the \textit{Gaia} PSF is not explicitly convolved with the simulated images because this would substantially increase the computational cost. Even a simplified treatment using a single empirical PSF increases the processing time by a factor of $\sim$100, making it incompatible with the DR4 processing schedule considering the allocated computational resources at Centre National des Etudes Spatiales (CNES; the French space agency). To partially address this issue, we modelled the central quasar as an exponential profile with a non-zero scale length rather than a Dirac delta function.

This approximation affects the interpretation of the fitted structural parameters, which cannot necessarily be regarded as unbiased estimates of the intrinsic source properties. In particular, the effective radius and Sérsic index may be affected by PSF smearing, especially for compact sources whose effective radii approach \textit{Gaia}'s angular resolution ($\sim$180 mas). The impact is expected to be smaller for well-resolved sources, which dominate the catalogue, although residual biases cannot be excluded.

\subsection{The profiles} \label{profiles}
An automatic data reduction pipeline has been developed to extract the surface brightness profile from \textit{Gaia} data. The light profile used to model the quasars is an exponential nucleus (central quasar) and a \sersic for the host galaxy: 

\begin{itemize}
    \item Central quasar:  I$_{q}$(r) = I$_{C}$ exp(-r/r$_{d}$) \\
    \item Host galaxy:  $I_{g}(r) = I_{Re} exp\Bigg(-b_n \bigg(\Big(\frac{r}{Re}\Big)^{1/n} - 1\bigg)\Bigg)$,
\end{itemize}
where I$_{C}$ is the central intensity of the quasar, here r$_{d}$= 32.65 mas is the fixed scale length (which approximately corresponds to the \gaia line spread function and thus provides a good representation of a point-like source), $n$ is the \sersic index, $I_{Re}$ is the intensity of the host galaxy at the effective radius $Re$ and $b_n$ is a constant that depends on $n$, calculated using the analytical approximation from \cite{1989Capaccioli} and \cite{2005AJ....130.1535G}, $b_n = 1.9992n - 0.3271$, which is valid over a wide range of S\'ersic indexes (0.5 $< n <$ 10). 

For the galaxies, we successively fit three profiles: a free \sersic, a de Vaucouleurs and a bulge plus disc profile (referred to as combined profile). The last of these is a new addition compared to \gaia DR3. 
\begin{itemize}
    \item S\'ersic:  $$I(r) = I_{Re} exp\Bigg(-b_n \Big( (r/Re)^{1/n} -1\Big)\Bigg),$$\\
    \item de Vaucouleurs: $$ I(r) = I_{Re} exp\Bigg(-7.6697 \Big( (r/Re)^{1/4} -1\Big)\Bigg),$$
    \item bulge plus disc: $$ I(r) = I_{Re} exp\Bigg(-7.6697 \Big( (r/Re)^{1/4} -1\Big)\Bigg) + I_{C} exp(-r/r_{d}) ,$$
 \end{itemize}

\noindent where n is the \sersic index and $I_{Re}$ the intensity at the effective radius $Re$, $I_{c}$ the central intensity of the disc, and $r_{d}$ the scale length of the disc. 

For both galaxies and galaxies hosting a quasar, the shape parameters ellipticity, $\epsilon$, and position angle, $PA$ (measured from north to east), are also inferred (see \citealt{DR3-DPACP-153} for details). 

\subsection{The Radon transform} \label{radon}
The profile fitting relies on the Radon transform, as described in detail by \cite{2013Krone-Martins} and applied to \gaia data in \cite{DR3-DPACP-153}. The Radon transform describes how \gaia rectangular pixels and its windowing scheme convert the continuous 2D flux of a source on the sky into 1D observations. For extended objects such as galaxies or quasar host galaxies, \gaia observations are therefore samples of the object’s signal in Radon space. Although the Radon transform has not been extensively used in astronomy \citep[see][]{LANZAVECCHIA1999152, Starck2003}, some studies suggest that it allows a better characterisation of galaxy position angles \citep{Stark2018}.

In practice, the windows observed for a source are stacked into a 2D array organised by transit angle, called a sinogram. For the AF windows, which are 1D, the process simply consists of stacking the windows. In the case of the 2D SM windows, the AC samples are binned into a single sample (as described in Sect.~\ref{pre-treatment}) so that the binned SM windows also become 1D and can therefore be stacked in the same array.

\subsection{The forward model} \label{fit}
The profile fitting is a forward model: synthetic sinograms computed from a theoretical profile (Sect.~\ref{profiles}) are compared with the observed ones by solving the minimisation problem
\begin{equation}
\min_{p} \, \| f(p) - d \|^{2},
\end{equation}
where $p$ is the vector of the model parameters, $f(p)$ is the forward model evaluated for the parameter vector $p$, and $d$ is the vector of observed AF and SM data. The fit proceeds in two phases.

\paragraph{Phase 1: Global exploration.}
In the first phase, two observed sinograms are generated for each source using the Radon transform: one from the median AF windows (produced as described in Sect. 2.3) and the other from the binned SM windows. We randomly selected the profile parameters within the a priori bounds given in Table \ref{bounds} and produce a synthetic 2D image of the source (pixel size $58.933$ mas x $58.933$ mas). AF and SM synthetic windows are extracted from it according to the transit angles of the observations, and synthetic AF and SM sinograms are produced. It should be noted that, to make it feasible to process the large volume of data, the synthetic images is not convolved with the \textit{Gaia} PSF. 

A global exploration of the parameter space is carried out by sampling from a multivariate normal distribution to identify the region of parameter space likely to contain the global minimum. This optimisation is applied to the two sinograms corresponding to the median AF and binned SM windows. It provides an initial estimate of the model parameters.

\paragraph{Phase 2: Local refinement.}
For the second phase of the fitting, the outcome of the first stage is then used to initialise a local optimisation with restricted parameter bounds. The local refinement relies on a Newton-type method based on partial derivatives.

This second phase, introduced in \gaia DR4, replaces the approach adopted in DR3. Although the median AF windows provide a higher signal-to-noise ratio, their construction requires the individual AF windows to be aligned and combined using spline interpolation, resulting in some loss of information. The optimisation is therefore applied to the ten original individual sinograms (nine from the individual AF[1--9] windows and one from the binned SM windows) instead of the two used in the first phase, resulting in a problem defined over ten Radon spaces. This preserves the original data while still benefiting from the robust initial estimate provided by the median AF windows. The synthetic images generated in this step have a finer pixel scale (14.733 mas) and are centred according to the LPC values. They are also significantly smaller than those used in the first stage, as they are restricted to the spatial extent of the corresponding windows. 

At each iteration, the correction to be applied to the parameters is obtained by a least-squares calculation on the normal matrix of partial derivatives. Inverting this matrix yields the solution as well as the covariance matrix of all the determined parameters. The errors stored in the \textit{Gaia} archive are extracted from the diagonal of this covariance matrix. Convergence is achieved when the corrections to the parameters are no longer significant. Convergence is typically achieved in fewer than 20 iterations.

\begin{table*}[!h]
\centering
\caption[Domains of search of surface brightness profile parameters]{Domains of search of the surface brightness profile parameters. }
\label{bounds}
\begin{tabular}{lccccccc}
\hline
\hline
Profile   & Ic & I$_{Re}$  &  Re& $\epsilon$ & PA & S\'ersic Index\\
\hline
 Galaxy S\'ersic profile & - &  0-20   &  30-400\,000   & 0-0.99 & 0-180 &0.1-12\\
 Galaxy de Vaucouleurs profile  & -        &  0-20   &  30-400\,000   & 0-0.99 & 0-180 &\\
 Galaxy bulge+disc profile  & 0-50  &  0-20   &  30-400\,000   & 0-0.99 & 0-180 &\\
\hline
Host galaxy S\'ersic profile  & -  & 0-100    &   34-400\,000   & 0.01-0.99 & 0-180 & 0.1-12\\
Quasar exponential profile     & 0.1-45\,000   &    -      & -  & -      & - & - \\
\hline
\end{tabular}
\tablefoot{Ic is the central intensity [e-/s] of the exponential profile of the central quasar, I$_{Re}$ is the intensity [e-/s] of the \sersic and de Vaucouleurs profiles at the effective radius Re [mas] (that encompasses half of the total flux of the source), $\epsilon$ is the ellipticity of the source calculated as (1-b/a) where (a,b) are the semi-major and semi-minor axes of the source, PA [\deg] is the position angle of the source (from north to east) and the S\'ersic index, the index of the \sersic profile.}
\end{table*}

\section{Post-processing}\label{postproc}
The post-processing of galaxies aims to provide information on the characteristics and quality of each profile fit through three flags: \texttt{flags\_sersic}, \texttt{flags\_de\_vaucouleurs} and \texttt{flags\_combined} \citep{2026gdr4.reptE...13D}. It also discards the parameters of un-converged profile fits by setting their values to NaN.

For quasars, the pipeline fits a host galaxy plus a central quasar to each source. It is therefore necessary to distinguish between cases in which a genuine host galaxy is detected and those in which the host signal is due to remaining observational background noise. The post-processing step is designed to identify sources with reliable host galaxy parameters and to indicate cases where the fit is deemed non-robust or yields problematic parameter estimates.
Two flags are then raised: a boolean \texttt{host\_galaxy\_detected} and \texttt{host\_galaxy\_flag} that indicates the specificity of the fitting (see \citealt{2026gdr4.reptE...13D} for details).

\section{Results}\label{results}
Our pipeline processed the surface-brightness profiles of 3\,412\,904 galaxies, of which all have at least one converged profile (de Vaucouleurs). In addition to the de Vaucouleurs profile, the free \sersic profile converged for 84\% of the galaxies, while the bulge-plus-disc decomposition converged for 78\%. Of the 350\,108 quasar candidates analysed, host galaxies were securely identified and measured for 167\,880.

The results are included in the extragalactic tables \texttt{galaxy\_candidates} and \texttt{qso\_candidates} \citep{2026gdr4.reptE...13D} that accompany \gaia DR4. The origin of the quasars analysed (as detailed in Sect.~\ref{qso_input}) can be found in the \texttt{qso\_morphology\_input\_list} table \citep{2026gdr4.reptE...13D}. The \texttt{galaxy\_candidates} and \texttt{qso\_candidates} tables compile, for a large number of extragalactic objects, the parameters measured by all DPAC processing modules that classify or analyse extragalactic objects (e.g. surface-brightness profiles, variability profiles, redshift measurements, source classifications). Consequently, these tables contain many more sources than were analysed in the present work. We refer the reader to Appendix \ref{ADQL} for typical ADQL (Astronomical Data Query Language) \citep{2007ASPC..382..381P} queries of these tables.

\begin{figure*}[h]
    \centerline{
    \includegraphics[width=0.99\textwidth]{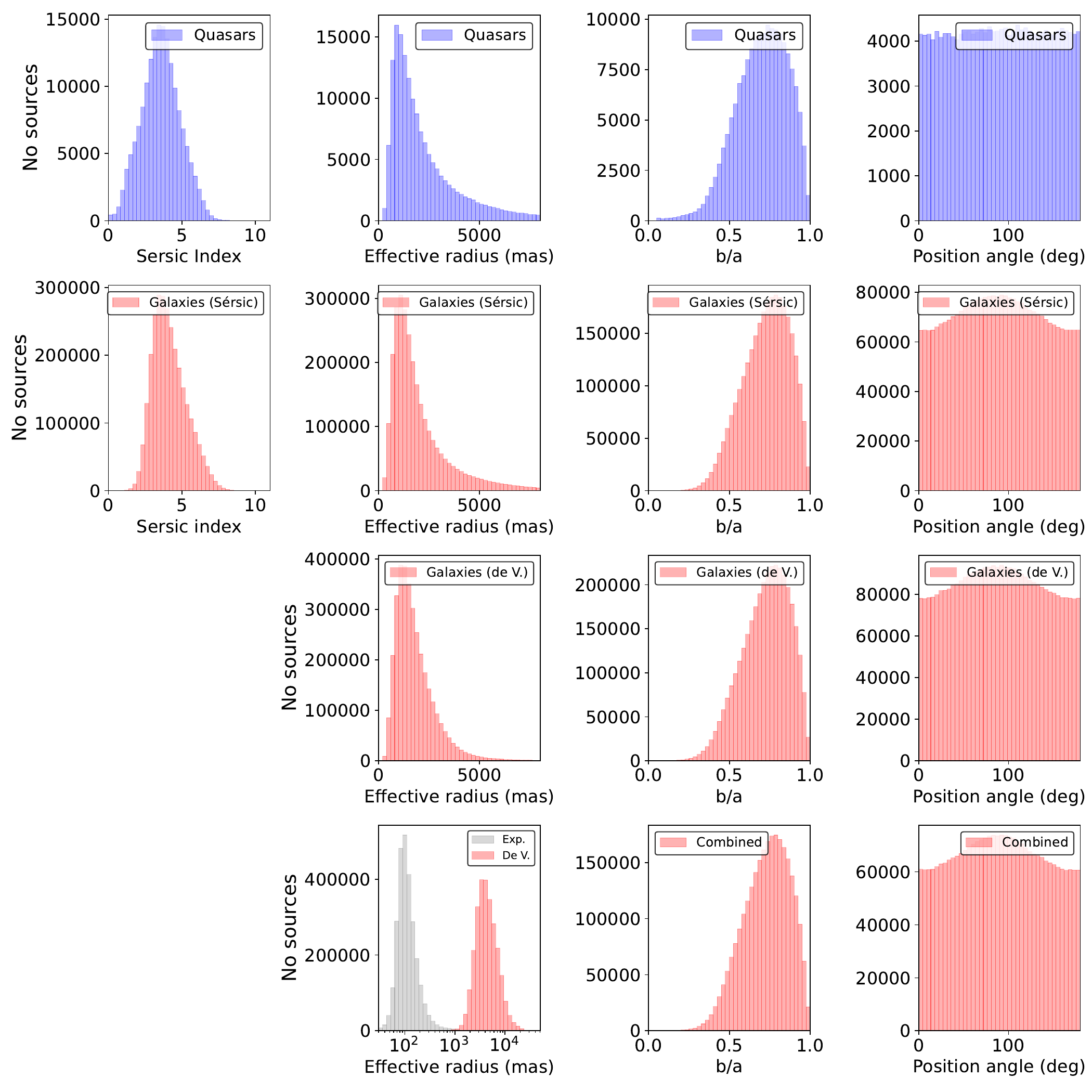}
      }
    \label{parameters}
    \caption{Distribution of the parameters of the surface brightness profiles of the 167\,880 host galaxies of quasars (\textit{top row}) and of the $\sim 3.4$ million galaxies fitted with Sérsic (\textit{second row}), de Vaucouleurs (\textit{third row}), and bulge plus disc profiles (\textit{bottom row}). In the last profile, the same axis ratio and position angle were fitted to both the bulge and the disc.}
\end{figure*}

The distribution of the fitted parameters is presented in Fig. \ref{parameters}. Globally, the fitted parameters behave as expected and are mostly consistent with the \gaia DR3 results. The \sersic index distribution peaks around 3.5–4.0, as expected for classical bulges. The same behaviour is now observed for quasar host galaxies, whereas in \gaia DR3 the \sersic index distribution for the $\sim16\,000$ identified hosts peaked around 0.8. This difference is likely due to the much larger sample available in DR4 (about ten times more sources). The effective radii of galaxies and host galaxies (the effective radius encloses half of the light) peak around $\sim$1\,100 mas, which is the typical size at which \textit{Gaia}'s detector encompasses one effective radius of the sources. These galaxies correspond to ellipticals with a typical effective radius (for index$\sim$4) ranging from 1 to a few tens of kpc. The axis ratios (b/a) peak around 0.8, as observed in cosmological simulations \citep{2023Petit} or in large surveys such as SDSS. The distribution of position angles of galaxies appears to be non-uniform, with a peak value around 90\degr. This effect has already been observed in DR3 and results from the tendency of the fitting process to converge towards a mean position angle of 90\degr when the source is close to circular. This effect is not visible in the distribution of position angles of quasar host galaxies. This probably results from the lower number of quasars analysed compared to galaxies.

\begin{figure}[htb]
    \includegraphics[width=0.48\textwidth]{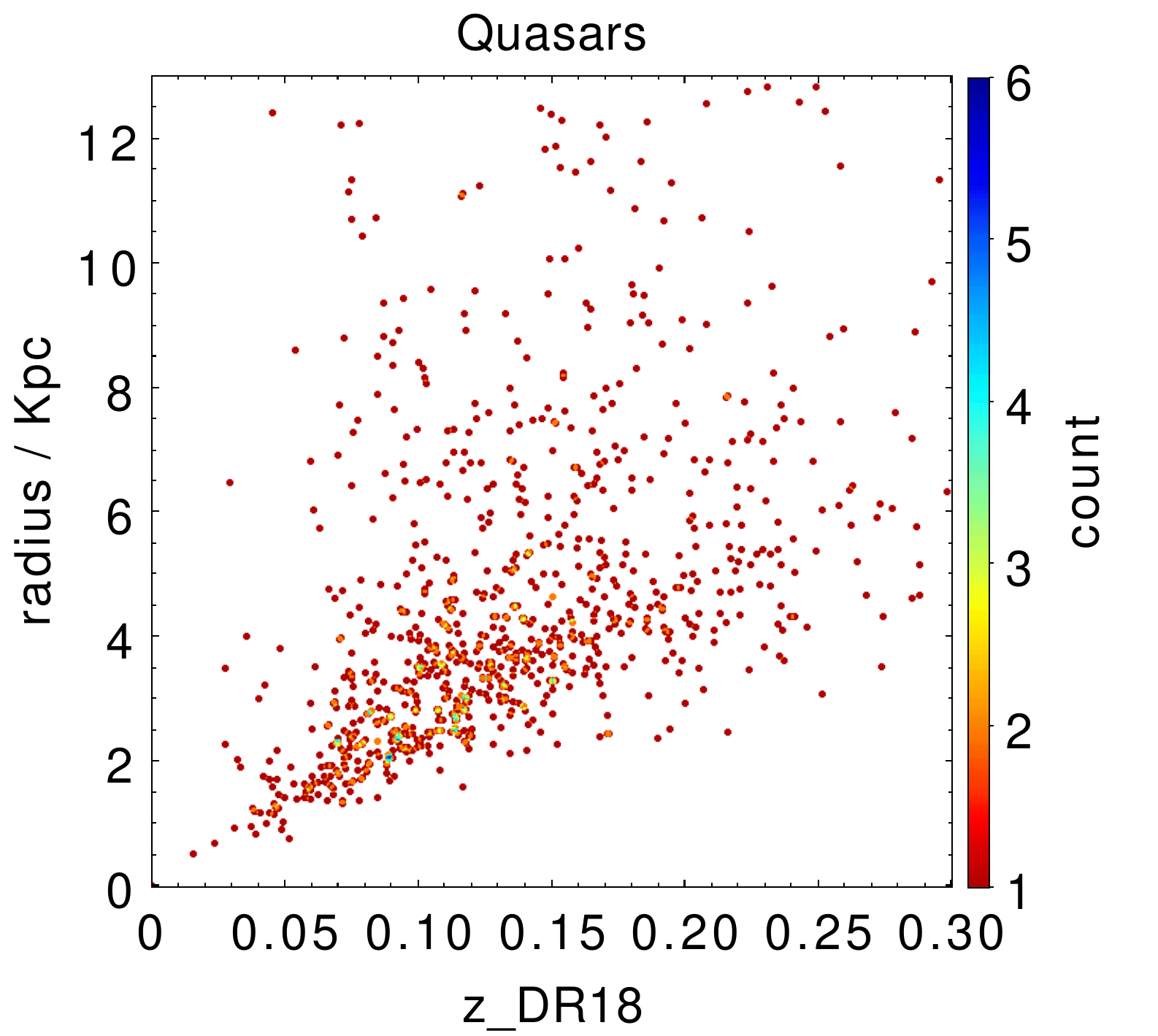} 
    \includegraphics[width=0.48\textwidth]{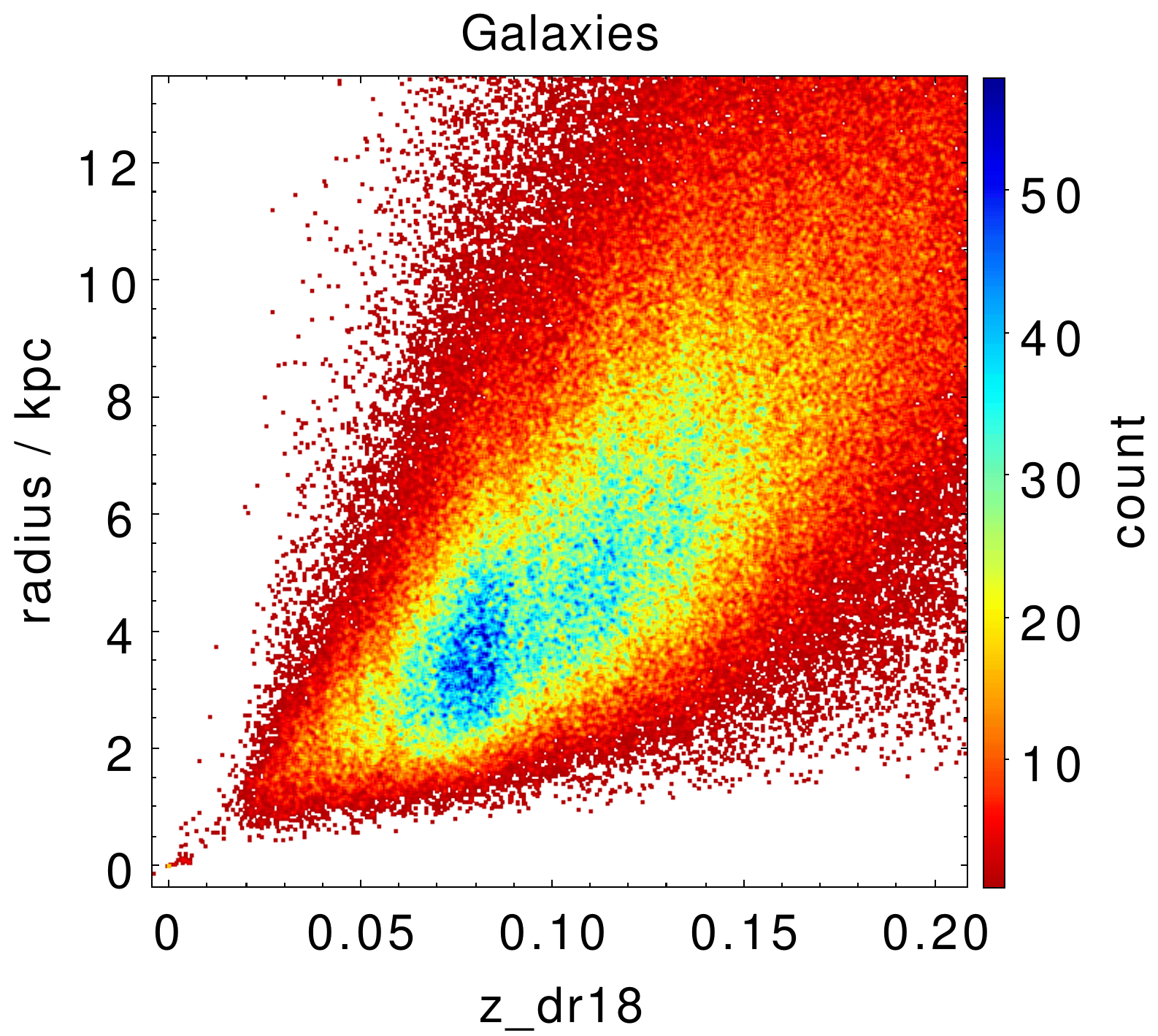} 
    \label{rad_z}
    \caption{Distribution of effective radii against redshifts for quasars' host galaxies (\textit{top}) with a \sersic index of  $\sim$4 and for the de Vaucouleurs profile of galaxies (\textit{bottom}; \sersic index = 4), for the sources with a spectroscopic redshift in SDSS DR18.}
\end{figure}

Figure \ref{rad_z}  shows the effective radii of galaxies and quasar host galaxies as a function of redshift. A direct comparison of effective radii derived from free Sérsic fits is complicated by the well-known degeneracy between the \sersic index and the effective radius: lower \sersic indices are associated with smaller effective radii, and vice versa. We therefore restrict the analysis to sources well described by a de Vaucouleurs profile (i.e. with Sérsic indices close to 4) and having spectroscopic redshifts from SDSS DR18. For these sources, the effective radii are converted to physical units (kpc). For galaxies, the selection produces a list of 168\,000 sources. For quasars, the selection leaves only 9\,000 host galaxies. The two distributions are similar, showing a slight increase in the radii with redshift, which appears to be due to the changing physical resolution. Presumably, this trend reflects the fact that \textit{Gaia}'s fixed angular resolution corresponds to increasingly larger physical scales at higher redshift. Overall, galaxies and quasar host galaxies have effective radii peaking close to 4 kpc but ranging from 1 to 10 kpc, consistent with typical ellipticals. The host galaxies have sizes consistent with normal ellipticals in the local Universe. 

There are 201\,000 sources analysed by both the quasar and galaxy pipelines. However, the fitted models differ: the quasar pipeline fits a combination of a point-like quasar component and a \sersic host galaxy, whereas the most complex model in the galaxy pipeline consists of a de Vaucouleurs bulge plus an exponential disc. As a result, a direct comparison of the fitted structural parameters is not meaningful. The only directly comparable quantities are the shape parameters, which show excellent agreement between the two pipelines.

\section{Evolution since DR3 and known issues}\label{DR3}
\subsection{What has changed since DR3}
The input lists processed for DR4 have evolved since DR3. The algorithm of fitting has also evolved, and the number of transits by source increased even if its rate number decreased after the update of the parameters on the VPU as mentioned in Sect. \ref{ssection:fluxcorr}. It is interesting to evaluate the impact of these changes on the fitted parameters. 

\begin{figure}
      \includegraphics[width=0.46\textwidth]{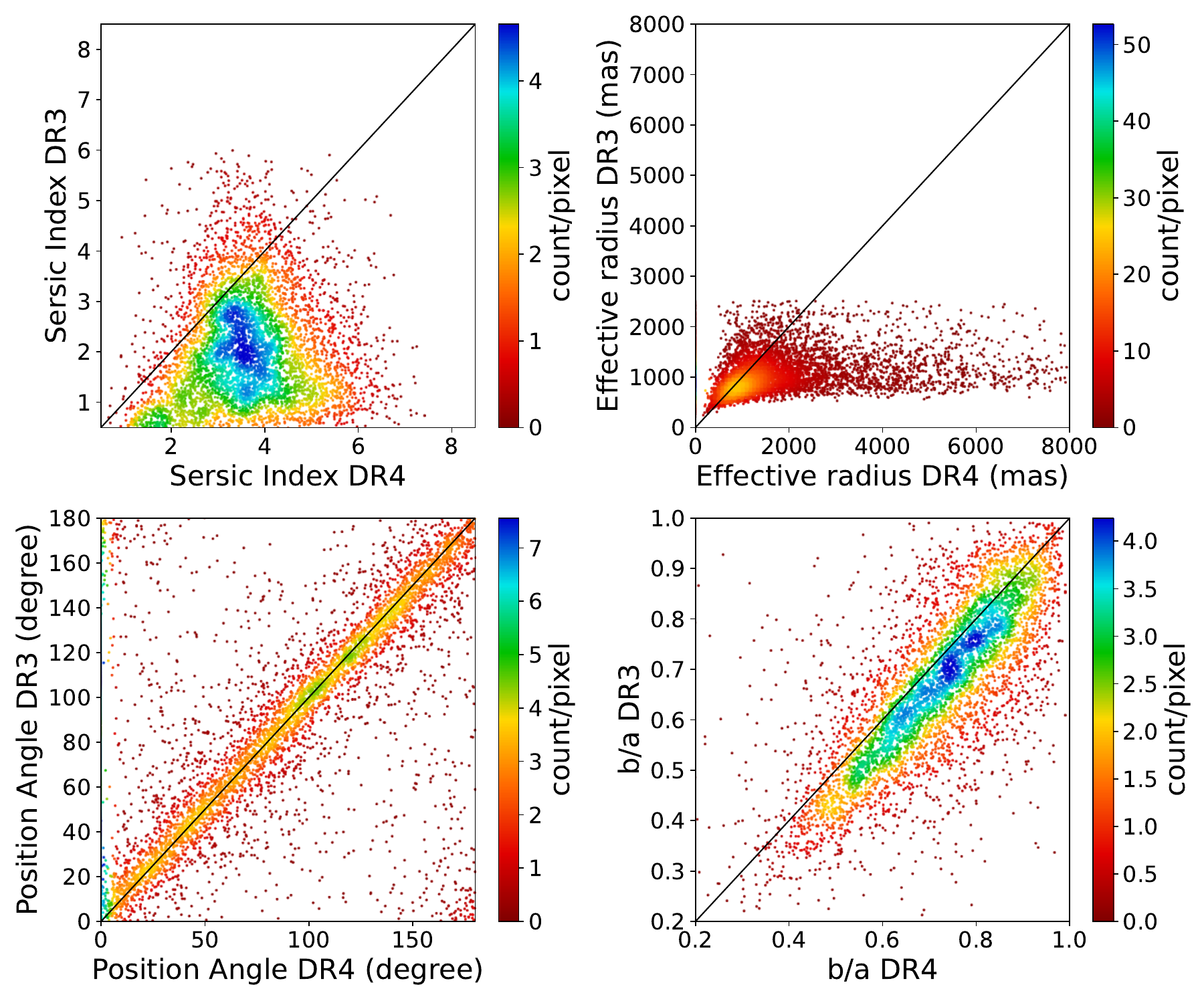} 
      \label{qso_DR3_DR4}
      \caption{Comparison of the quasars' host galaxy parameters in DR3 and DR4.}
\end{figure}

We compare in Fig. \ref{qso_DR3_DR4} the fitted parameters describing the host galaxies of quasars for the $\sim$10\,000 common host galaxies between DR3 and DR4. The shape parameters (b/a and PA) agree between the two data releases. This is not the case for \sersic index and radius. This is explained by the fact that the size of the pixel of the simulated images used in the forward model has been divided by 4 compared to what was used for the DR3. The central part of the flux in the window is now decomposed into more simulated pixels, smoothing the inner profile. The resulting fitted \sersic index is naturally smaller, leading directly to smaller effective radii. The \sersic profile is indeed highly dependent on the instrument's resolution and, in these cases, on the resolution of the simulations within the direct model.  

\begin{figure}
    \includegraphics[width=0.48\textwidth]{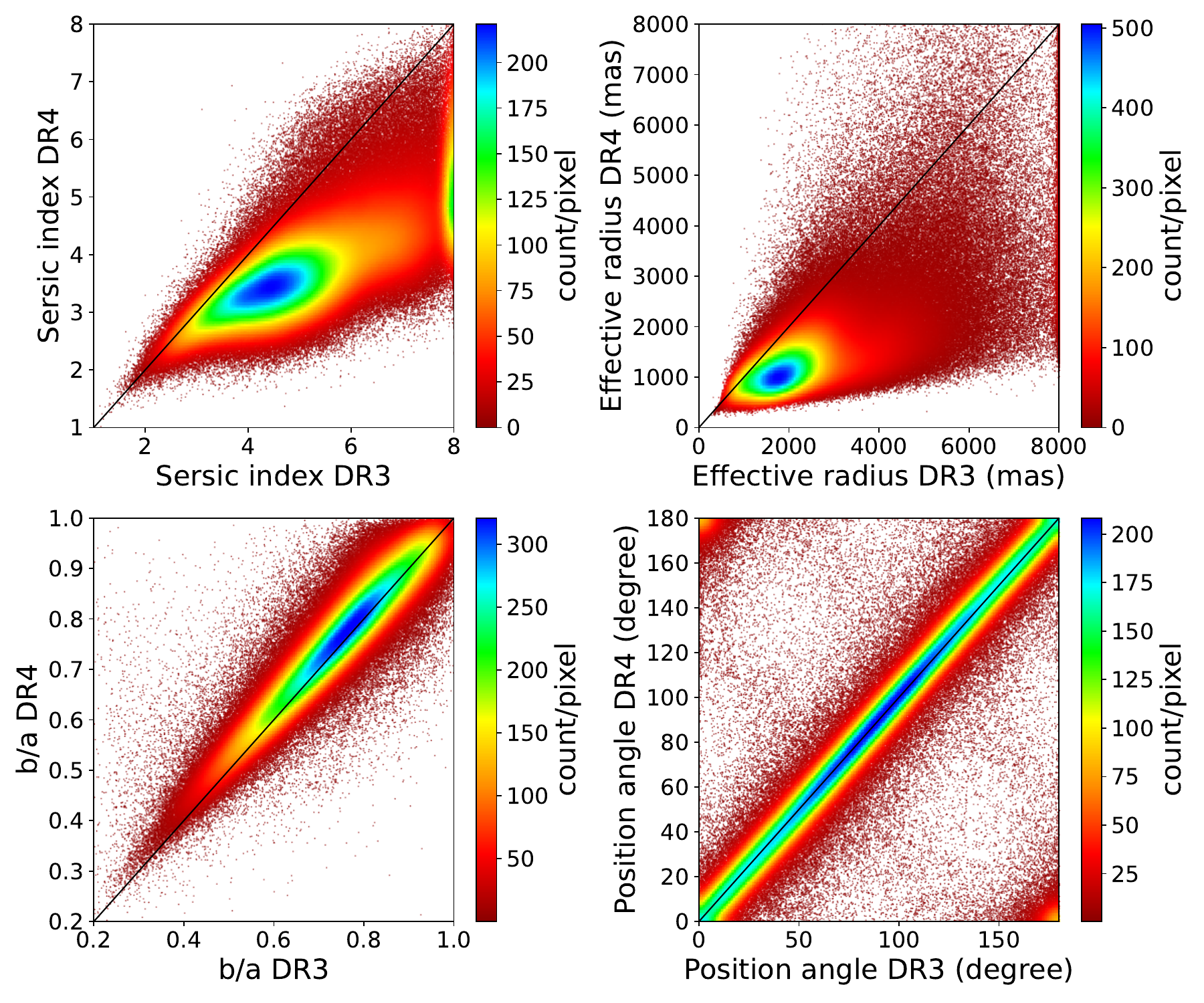} 
      \label{gal_ser_DR3_DR4}
    \caption{Comparison of the \sersic galaxy parameters in DR3 and DR4.}
\end{figure}

\begin{figure}
   \includegraphics[width=0.48\textwidth]{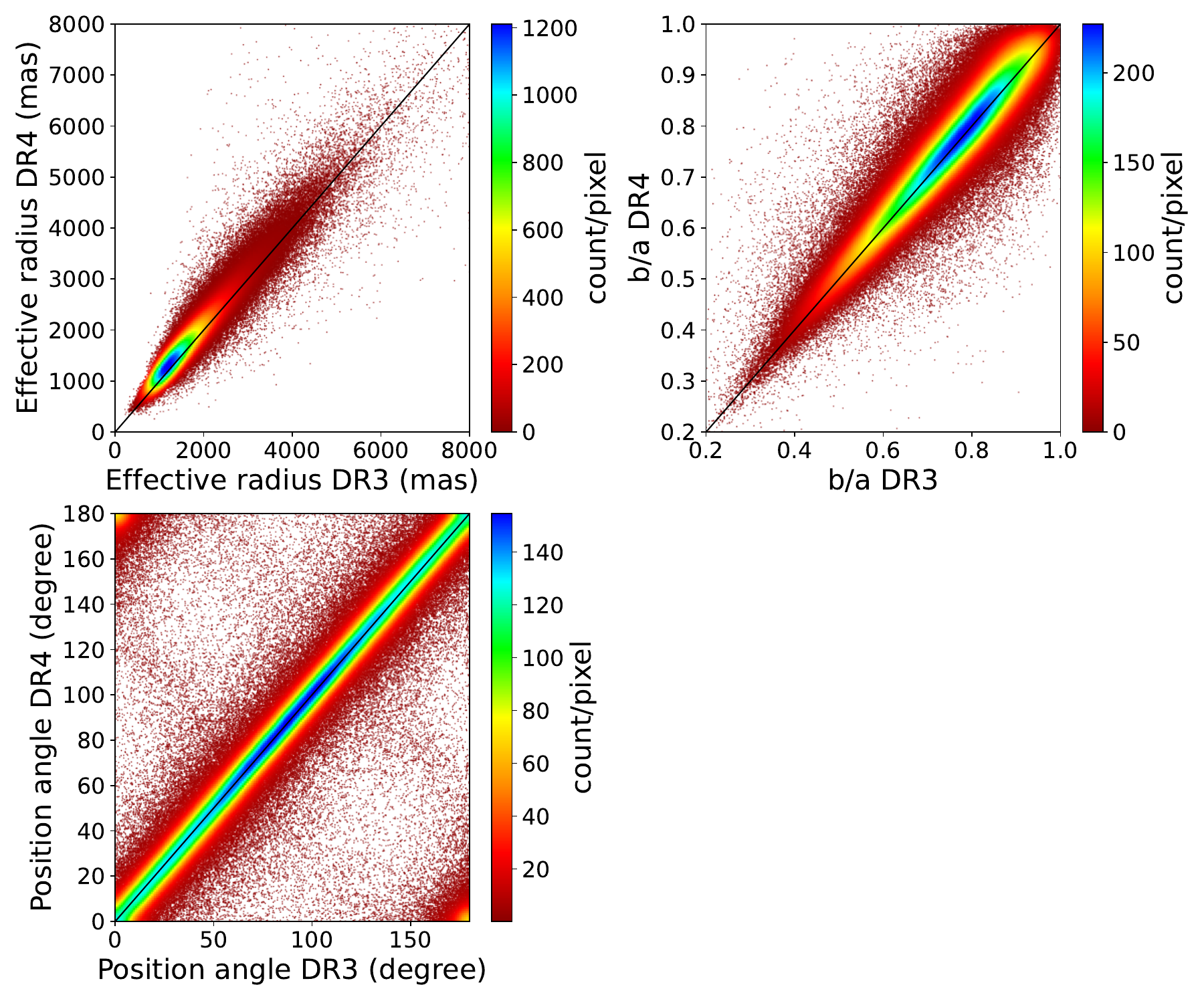}
      \label{gal_dev_DR3_DR4}
    \caption{Comparison of the de Vaucouleurs galaxy parameters in DR3 and DR4.}
\end{figure}

Figures \ref{gal_ser_DR3_DR4} and \ref{gal_dev_DR3_DR4} present the comparison of the parameters of the \sersic and the de Vaucouleurs profiles for the $\sim$600\,000 common galaxies to DR3 and DR4. As for quasars, the shape parameters of both profiles agree well with DR3. Globally, the comparison of the de Vaucouleurs is in full agreement; this is not the case for the index of the \sersic model. As in the comparison of host galaxies of quasars, the indices tend to be smaller in  DR4 than in DR3. This is a direct consequence of the improved resolution of the simulated images in the forward model. As a result, the effective radii also tend to be smaller, since larger \sersic indices are associated with larger effective radii. Altogether, we can conclude that DR3 and DR4 are in close agreement.

\subsection{Known issues}
The CU4 surface brightness profile modules fit profiles using high-resolution observations collected within a 
2.5 \arcsec radius. For most sources, this region extends to less than one effective radius, meaning that the fit is constrained by less than half of the total flux of the galaxy. As a result, the solutions of the most extended sources are less reliable. It has been observed that, in such cases, the pipeline tends to analyse the bulge properties rather than the galaxy as a whole.

There is an over-representation of galaxies with position angles around 90\degr. This results from the fact that when the source has a very low ellipticity, the algorithm converges towards 90\degr. This is not visible in the quasar results only because the number of sources is low, but it should be present, as it is a feature of the forward model. This feature has also been noticed in the DR3 results. 

\section{Catalogue overview}\label{catalogue}
The pipeline provides the surface brightness profile parameters for all analysed sources. These parameters are stored in the \href{https://gea.esac.esa.int/archive/documentation/GDR4/Gaia_archive/chap_datamodel/sec_dm_extra--galactic_tables/ssec_dm_galaxy_candidates.html}{\textbf{galaxy\_candidates}} and the \href{https://gea.esac.esa.int/archive/documentation/GDR4/Gaia_archive/chap_datamodel/sec_dm_extra--galactic_tables/ssec_dm_qso_candidates.html}{\textbf{qso\_candidates}} tables. Each table also includes flags describing the quality and outcome of the profile fitting: \href{https://gea.esac.esa.int/archive/documentation/GDR4/Gaia_archive/chap_datamodel/sec_dm_extra--galactic_tables/ssec_dm_galaxy_candidates.html#galaxy_candidates-flags_sersic}{\textbf{flags\_sersic}}, \href{https://gea.esac.esa.int/archive/documentation/GDR4/Gaia_archive/chap_datamodel/sec_dm_extra--galactic_tables/ssec_dm_galaxy_candidates.html#galaxy_candidates-flags_de_vaucouleurs}{\textbf{flags\_de\_vaucouleurs}}, \href{https://gea.esac.esa.int/archive/documentation/GDR4/Gaia_archive/chap_datamodel/sec_dm_extra--galactic_tables/ssec_dm_galaxy_candidates.html#galaxy_candidates-flags_combined}{\textbf{flags\_combined}} for the galaxies and \href{https://gea.esac.esa.int/archive/documentation/GDR4/Gaia_archive/chap_datamodel/sec_dm_extra--galactic_tables/ssec_dm_qso_candidates.html#qso_candidates-host_galaxy_flag}{\textbf{host\_galaxy\_flag}} for the quasars. The flag \href{https://gea.esac.esa.int/archive/documentation/GDR4/Gaia_archive/chap_datamodel/sec_dm_extra--galactic_tables/ssec_dm_qso_candidates.html#qso_candidates-host_galaxy_detected}{\textbf{host\_galaxy\_detected}} is also provided in the \href{https://gea.esac.esa.int/archive/documentation/GDR4/Gaia_archive/chap_datamodel/sec_dm_extra--galactic_tables/ssec_dm_qso_candidates.html}{\textbf{qso\_candidates}} table to indicate when the host galaxy around the central quasar is detected by \gaia. 

The sources analysed by our pipeline represent only a subset of those contained in the \href{https://gea.esac.esa.int/archive/documentation/GDR4/Gaia_archive/chap_datamodel/sec_dm_extra--galactic_tables/ssec_dm_qso_candidates.html}{\textbf{qso\_candidates}} and \href{https://gea.esac.esa.int/archive/documentation/GDR4/Gaia_archive/chap_datamodel/sec_dm_extra--galactic_tables/ssec_dm_galaxy_candidates.html}{\textbf{galaxy\_candidates}} tables, because the pipeline was applied to external input lists compiled by our team rather than to the full set of sources classified as quasars or galaxies by the DPAC classification modules.

\section{Conclusions}\label{conclusion}
We present the \gaia DPAC CU4 surface brightness profile pipeline, which we used to analyse the light profile of galaxies from the local Universe (z$<$0.45) and to find and fit host galaxies of quasars.

The extragalactic sources analysed by the pipeline were selected from input lists compiled in advance. For quasars, several major catalogues of quasars and candidates were compiled. For galaxies, we used a machine learning analysis of \gaia DR3 combined with the WISE survey to identify extended sources. Both lists favour purity at the expense of completeness but are not completely free of contamination. Of these lists, we only retained the sources that have at least 20 \gaia observations that together cover at least 80\% of the surface area of the source. The quasars are also filtered to select those that show clear evidence of spatial extension, as most of the quasars are point-like. The pipeline has processed the data collected during the first five years of operations of the satellite, which represents $\sim 450$ million transits.

Surface brightness profiles have been fit to the observations of the sources in a global iterative strategy based on a forward model with a Bayesian exploration of the parameter space that tends to best reproduce the AF and SM observations of \gaia through simulations. The combination of parameters leading to the lowest difference between the observations and the simulations is then selected as the fitted profile. We analysed quasars with a two-component profile: the central quasar described by an exponential and the host galaxy represented by a \sersic profile. All the galaxies were analysed with three separate profiles: a \sersic, a de Vaucouleurs, and a bulge plus disc profile. 

A post-processing step was applied to the results to flag the sources according to the outcome of the fitting process and to select the quasar host galaxies that have been effectively measured.

The pipeline identified 167\,880 host galaxies around quasars, which is three times more than were published in \gaia DR3. Regarding galaxies, 3\,412\,904  were successfully analysed at least with one profile (three times more than in DR3), and three profiles are published. Most of the sources analysed in this work are compact with effective radii smaller than 2\arcsec, and have never been resolved from the ground. 

The results are released in the \gaia DR4 associated tables 
{{qso\_candidates}}, 
{{qso\_morphology\_input\_list}},
{{galaxy\_candidates,}} and {{galaxy\_morphology\_input\_list}}
and offer for the first time an all-sky, space-based catalogue of the morphology of galaxies and of galaxies hosting quasars in the visible wavelengths derived from exceptional data. 

The final data release of \gaia\ (DR5) is foreseen not before the end of 2030 and will encompass the full set of observations collected over the entire mission lifetime. Compared to DR4, the number of transits per source will approximately double, owing to a total of ten years of observations. This will yield a drastically improved signal-to-noise ratio and angular coverage for all sources, ultimately leading to significantly more precise and refined morphological solutions.

\begin{acknowledgements}
This work is part of the reduction of the \gaia satellite observations (https://www.cosmos.esa.int/gaia).
The \textit{\gaia} space mission is operated by the European Space Agency, and the data are being processed by the \textit{Gaia} Data
Processing and Analysis Consortium (DPAC, https://www.cosmos.esa.int/web/gaia/dpac/consortium)). The \gaia archive
website is https://archives.esac.esa.int/gaia. Funding for the DPAC is provided by national institutions, in particular the institutions participating in the \textit{Gaia} Multi Lateral Agreement (MLA).\\ 
We acknowledge the French “Centre National d’Etudes Spatiales” (CNES), the French national program PN-GRAM and Action Sp\'ecifique \textit{Gaia} as well as Observatoire Aquitain des Sciences de l'Univers (OASU) for financial support over the years. We also acknowledge funding from the Brazilian Fapesp institution as well as from Brazilian-French cooperation institution CAPES/COFECUB. \\
Our work was eased by the use of the data handling and visualisation software TOPCAT \citep{2005Taylor}.
This research has made use of "Aladin sky atlas" developed at CDS, Strasbourg Observatory, France \citep{Aladin2014ASPC..485..277B, Aladin2000A&AS..143...33B}.
This research has made use of the VizieR catalogue access tool, CDS, Strasbourg, France.
\end{acknowledgements}

\bibliographystyle{aa}
\bibliography{cu4_bibliography}

@ARTICLE{2023ApJS..267...44A,
       author = {{Almeida}, Andr{\'e}s and {Anderson}, Scott F. and {Argudo-Fern{\'a}ndez}, Maria and {Badenes}, Carles and {Barger}, Kat and {Barrera-Ballesteros}, Jorge K. and {Bender}, Chad F. and {Benitez}, Erika and {Besser}, Felipe and {Bird}, Jonathan C. and {Bizyaev}, Dmitry and {Blanton}, Michael R. and {Bochanski}, John and {Bovy}, Jo and {Brandt}, William Nielsen and {Brownstein}, Joel R. and {Buchner}, Johannes and {Bulbul}, Esra and {Burchett}, Joseph N. and {Cano D{\'\i}az}, Mariana and {Carlberg}, Joleen K. and {Casey}, Andrew R. and {Chandra}, Vedant and {Cherinka}, Brian and {Chiappini}, Cristina and {Coker}, Abigail A. and {Comparat}, Johan and {Conroy}, Charlie and {Contardo}, Gabriella and {Cortes}, Arlin and {Covey}, Kevin and {Crane}, Jeffrey D. and {Cunha}, Katia and {Dabbieri}, Collin and {Davidson}, James W. and {Davis}, Megan C. and {de Andrade Queiroz}, Anna Barbara and {De Lee}, Nathan and {M{\'e}ndez Delgado}, Jos{\'e} Eduardo and {Demasi}, Sebastian and {Di Mille}, Francesco and {Donor}, John and {Dow}, Peter and {Dwelly}, Tom and {Eracleous}, Mike and {Eriksen}, Jamey and {Fan}, Xiaohui and {Farr}, Emily and {Frederick}, Sara and {Fries}, Logan and {Frinchaboy}, Peter and {G{\"a}nsicke}, Boris T. and {Ge}, Junqiang and {Gonz{\'a}lez {\'A}vila}, Consuelo and {Grabowski}, Katie and {Grier}, Catherine and {Guiglion}, Guillaume and {Gupta}, Pramod and {Hall}, Patrick and {Hawkins}, Keith and {Hayes}, Christian R. and {Hermes}, J.~J. and {Hern{\'a}ndez-Garc{\'\i}a}, Lorena and {Hogg}, David W. and {Holtzman}, Jon A. and {Ibarra-Medel}, Hector Javier and {Ji}, Alexander and {Jofre}, Paula and {Johnson}, Jennifer A. and {Jones}, Amy M. and {Kinemuchi}, Karen and {Kluge}, Matthias and {Koekemoer}, Anton and {Kollmeier}, Juna A. and {Kounkel}, Marina and {Krishnarao}, Dhanesh and {Krumpe}, Mirko and {Lacerna}, Ivan and {Lago}, Paulo Jakson Assuncao and {Laporte}, Chervin and {Liu}, Chao and {Liu}, Ang and {Liu}, Xin and {Lopes}, Alexandre Roman and {Macktoobian}, Matin and {Majewski}, Steven R. and {Malanushenko}, Viktor and {Maoz}, Dan and {Masseron}, Thomas and {Masters}, Karen L. and {Matijevic}, Gal and {McBride}, Aidan and {Medan}, Ilija and {Merloni}, Andrea and {Morrison}, Sean and {Myers}, Natalie and {M{\'e}sz{\'a}ros}, Szabolcs and {Negrete}, C. Alenka and {Nidever}, David L. and {Nitschelm}, Christian and {Oravetz}, Daniel and {Oravetz}, Audrey and {Pan}, Kaike and {Peng}, Yingjie and {Pinsonneault}, Marc H. and {Pogge}, Rick and {Qiu}, Dan and {Ramirez}, Solange V. and {Rix}, Hans-Walter and {Fern{\'a}ndez Rosso}, Daniela and {Runnoe}, Jessie and {Salvato}, Mara and {Sanchez}, Sebastian F. and {Santana}, Felipe A. and {Saydjari}, Andrew and {Sayres}, Conor and {Schlaufman}, Kevin C. and {Schneider}, Donald P. and {Schwope}, Axel and {Serna}, Javier and {Shen}, Yue and {Sobeck}, Jennifer and {Song}, Ying-Yi and {Souto}, Diogo and {Spoo}, Taylor and {Stassun}, Keivan G. and {Steinmetz}, Matthias and {Straumit}, Ilya and {Stringfellow}, Guy and {S{\'a}nchez-Gallego}, Jos{\'e} and {Taghizadeh-Popp}, Manuchehr and {Tayar}, Jamie and {Thakar}, Ani and {Tissera}, Patricia B. and {Tkachenko}, Andrew and {Hernandez Toledo}, Hector and {Trakhtenbrot}, Benny and {Fern{\'a}ndez-Trincado}, Jos{\'e} G. and {Troup}, Nicholas and {Trump}, Jonathan R. and {Tuttle}, Sarah and {Ulloa}, Natalie and {Vazquez-Mata}, Jose Antonio and {Vera Alfaro}, Pablo and {Villanova}, Sandro and {Wachter}, Stefanie and {Weijmans}, Anne-Marie and {Wheeler}, Adam and {Wilson}, John and {Wojno}, Leigh and {Wolf}, Julien and {Xue}, Xiang-Xiang and {Ybarra}, Jason E. and {Zari}, Eleonora and {Zasowski}, Gail},
        title = "{The Eighteenth Data Release of the Sloan Digital Sky Surveys: Targeting and First Spectra from SDSS-V}",
      journal = {\apjs},
         year = 2023,
        month = aug,
       volume = {267},
       number = {2},
          eid = {44},
        pages = {44},
          doi = {10.3847/1538-4365/acda98},
archivePrefix = {arXiv},
       eprint = {2301.07688},
 primaryClass = {astro-ph.GA},
       adsurl = {https://ui.adsabs.harvard.edu/abs/2023ApJS..267...44A}
}

@MISC{2026gdr4.reptE...13D,
       author = {{Ducourant}, C. and {Teixeira}, R. and {Galluccio}, L. and {Krone-Martins}, A. and {Le Campion}, J.-F.},
        title = "{Gaia DR4 documentation Chapter 13: Surface brightness profiles of extragalactic
sources}",
 howpublished = {Gaia DR4 documentation, European Space Agency; Gaia Data Processing and Analysis Consortium. Online at html:
\url{https://gea.esac.esa.int/archive/documentation/GDR4/index.html}, id. 13},
         year = 2026,
        month = dec,
          eid = {13},
        pages = {13},
       adsurl = {https://ui.adsabs.harvard.edu/abs/2026gdr4.reptE...13D}
}

@INPROCEEDINGS{2007ASPC..382..381P,
       author = {{Plante}, R.},
        title = "{Chapter 36: The Astronomical Dataset Query Language (ADQL)}",
    booktitle = {The National Virtual Observatory: Tools and Techniques for Astronomical Research},
         year = 2007,
       editor = {{Graham}, Matthew J. and {Fitzpatrick}, Michael J. and {McGlynn}, Thomas A.},
       series = {Astronomical Society of the Pacific Conference Series},
       volume = {382},
        month = jan,
        pages = {381},
       adsurl = {https://ui.adsabs.harvard.edu/abs/2007ASPC..382..381P}
}

@UNPUBLISHED{LL:LL-061,
author = {L.~Lindegren},
title={{L}ocal plane coordinates for the detailed analysis of complex {G}aia sources},
institution={Lund Observatory},
year={2022},
month={November},
url={https://dms.cosmos.esa.int/COSMOS/doc_fetch.php?id=504573},
note={{G}AIA-C3-TN-LU-LL-061},
type={Technical Note} 
}

@ARTICLE{2023PrA....41..198J,
       author = {{Jiang}, Nan and {Liu}, Jia-cheng and {Zhu}, Zi and {Liu}, Niu},
        title = "{An Introduction of the 3rd Realization of the International Celestial Reference Frame (ICRF3)}",
      journal = {Progress in Astronomy},
         year = 2023,
        month = jun,
       volume = {41},
        pages = {198-239},
          doi = {10.3969/j.issn.1000-8349.2023.02.04},
       adsurl = {https://ui.adsabs.harvard.edu/abs/2023PrA....41..198J}
}

@ARTICLE{2018AJ....155..229F,
       author = {{Frouard}, Julien and {Johnson}, Megan C. and {Fey}, Alan and {Makarov}, Valeri V. and {Dorland}, Bryan N.},
        title = "{Toward the ICRF3: Astrometric Comparison of the USNO 2016A VLBI Solution with ICRF2 and Gaia DR1}",
      journal = {\aj},
         year = 2018,
        month = jun,
       volume = {155},
       number = {6},
          eid = {229},
        pages = {229},
          doi = {10.3847/1538-3881/aabafa},
archivePrefix = {arXiv},
       eprint = {1804.10240},
 primaryClass = {astro-ph.GA},
       adsurl = {https://ui.adsabs.harvard.edu/abs/2018AJ....155..229F}
}

@MISC{2021gdr3.reptE...1D,
       author = {{de Bruijne}, J. and {Babusiaux}, C. and {Brown}, A. and {Casta{\~n}eda}, J. and {Cheek}, N. and {Crowley}, C. and {De Angeli}, F. and {Drimmel}, R. and {Fabricius}, C. and {Mart{\'\i}n-Fleitas}, J. and {Gracia-Abril}, G. and {Guerra}, R. and {Hutton}, A. and {Messineo}, R. and {Mora}, A. and {Nienartowicz}, K. and {Panem}, C. and {Portell}, J.},
        title = "{Gaia EDR3 documentation Chapter 1: Introduction}",
 howpublished = {Gaia EDR3 documentation, European Space Agency; Gaia Data Processing and Analysis Consortium. },
         year = 2021,
        month = mar,
          eid = {1},
        pages = {1},
       adsurl = {https://ui.adsabs.harvard.edu/abs/2021gdr3.reptE...1D}
}

@ARTICLE{2019ApJ...873..111I,
       author = {{Ivezi{\'c}}, {\v{Z}}eljko and {Kahn}, Steven M. and {Tyson}, J. Anthony and {Abel}, Bob and {Acosta}, Emily and {Allsman}, Robyn and {Alonso}, David and {AlSayyad}, Yusra and {Anderson}, Scott F. and {Andrew}, John and {Angel}, James Roger P. and {Angeli}, George Z. and {Ansari}, Reza and {Antilogus}, Pierre and {Araujo}, Constanza and {Armstrong}, Robert and {Arndt}, Kirk T. and {Astier}, Pierre and {Aubourg}, {\'E}ric and {Auza}, Nicole and {Axelrod}, Tim S. and {Bard}, Deborah J. and {Barr}, Jeff D. and {Barrau}, Aurelian and {Bartlett}, James G. and {Bauer}, Amanda E. and {Bauman}, Brian J. and {Baumont}, Sylvain and {Bechtol}, Ellen and {Bechtol}, Keith and {Becker}, Andrew C. and {Becla}, Jacek and {Beldica}, Cristina and {Bellavia}, Steve and {Bianco}, Federica B. and {Biswas}, Rahul and {Blanc}, Guillaume and {Blazek}, Jonathan and {Blandford}, Roger D. and {Bloom}, Josh S. and {Bogart}, Joanne and {Bond}, Tim W. and {Booth}, Michael T. and {Borgland}, Anders W. and {Borne}, Kirk and {Bosch}, James F. and {Boutigny}, Dominique and {Brackett}, Craig A. and {Bradshaw}, Andrew and {Brandt}, William Nielsen and {Brown}, Michael E. and {Bullock}, James S. and {Burchat}, Patricia and {Burke}, David L. and {Cagnoli}, Gianpietro and {Calabrese}, Daniel and {Callahan}, Shawn and {Callen}, Alice L. and {Carlin}, Jeffrey L. and {Carlson}, Erin L. and {Chandrasekharan}, Srinivasan and {Charles-Emerson}, Glenaver and {Chesley}, Steve and {Cheu}, Elliott C. and {Chiang}, Hsin-Fang and {Chiang}, James and {Chirino}, Carol and {Chow}, Derek and {Ciardi}, David R. and {Claver}, Charles F. and {Cohen-Tanugi}, Johann and {Cockrum}, Joseph J. and {Coles}, Rebecca and {Connolly}, Andrew J. and {Cook}, Kem H. and {Cooray}, Asantha and {Covey}, Kevin R. and {Cribbs}, Chris and {Cui}, Wei and {Cutri}, Roc and {Daly}, Philip N. and {Daniel}, Scott F. and {Daruich}, Felipe and {Daubard}, Guillaume and {Daues}, Greg and {Dawson}, William and {Delgado}, Francisco and {Dellapenna}, Alfred and {de Peyster}, Robert and {de Val-Borro}, Miguel and {Digel}, Seth W. and {Doherty}, Peter and {Dubois}, Richard and {Dubois-Felsmann}, Gregory P. and {Durech}, Josef and {Economou}, Frossie and {Eifler}, Tim and {Eracleous}, Michael and {Emmons}, Benjamin L. and {Fausti Neto}, Angelo and {Ferguson}, Henry and {Figueroa}, Enrique and {Fisher-Levine}, Merlin and {Focke}, Warren and {Foss}, Michael D. and {Frank}, James and {Freemon}, Michael D. and {Gangler}, Emmanuel and {Gawiser}, Eric and {Geary}, John C. and {Gee}, Perry and {Geha}, Marla and {Gessner}, Charles J.~B. and {Gibson}, Robert R. and {Gilmore}, D. Kirk and {Glanzman}, Thomas and {Glick}, William and {Goldina}, Tatiana and {Goldstein}, Daniel A. and {Goodenow}, Iain and {Graham}, Melissa L. and {Gressler}, William J. and {Gris}, Philippe and {Guy}, Leanne P. and {Guyonnet}, Augustin and {Haller}, Gunther and {Harris}, Ron and {Hascall}, Patrick A. and {Haupt}, Justine and {Hernandez}, Fabio and {Herrmann}, Sven and {Hileman}, Edward and {Hoblitt}, Joshua and {Hodgson}, John A. and {Hogan}, Craig and {Howard}, James D. and {Huang}, Dajun and {Huffer}, Michael E. and {Ingraham}, Patrick and {Innes}, Walter R. and {Jacoby}, Suzanne H. and {Jain}, Bhuvnesh and {Jammes}, Fabrice and {Jee}, M. James and {Jenness}, Tim and {Jernigan}, Garrett and {Jevremovi{\'c}}, Darko and {Johns}, Kenneth and {Johnson}, Anthony S. and {Johnson}, Margaret W.~G. and {Jones}, R. Lynne and {Juramy-Gilles}, Claire and {Juri{\'c}}, Mario and {Kalirai}, Jason S. and {Kallivayalil}, Nitya J. and {Kalmbach}, Bryce and {Kantor}, Jeffrey P. and {Karst}, Pierre and {Kasliwal}, Mansi M. and {Kelly}, Heather and {Kessler}, Richard and {Kinnison}, Veronica and {Kirkby}, David and {Knox}, Lloyd and {Kotov}, Ivan V. and {Krabbendam}, Victor L. and {Krughoff}, K. Simon and {Kub{\'a}nek}, Petr and {Kuczewski}, John and {Kulkarni}, Shri and {Ku}, John and {Kurita}, Nadine R. and {Lage}, Craig S. and {Lambert}, Ron and {Lange}, Travis and {Langton}, J. Brian and {Le Guillou}, Laurent and {Levine}, Deborah and {Liang}, Ming and {Lim}, Kian-Tat and {Lintott}, Chris J. and {Long}, Kevin E. and {Lopez}, Margaux and {Lotz}, Paul J. and {Lupton}, Robert H. and {Lust}, Nate B. and {MacArthur}, Lauren A. and {Mahabal}, Ashish and {Mandelbaum}, Rachel and {Markiewicz}, Thomas W. and {Marsh}, Darren S. and {Marshall}, Philip J. and {Marshall}, Stuart and {May}, Morgan and {McKercher}, Robert and {McQueen}, Michelle and {Meyers}, Joshua and {Migliore}, Myriam and {Miller}, Michelle and {Mills}, David J.},
        title = "{LSST: From Science Drivers to Reference Design and Anticipated Data Products}",
      journal = {\apj},
         year = 2019,
        month = mar,
       volume = {873},
       number = {2},
          eid = {111},
        pages = {111},
          doi = {10.3847/1538-4357/ab042c},
archivePrefix = {arXiv},
       eprint = {0805.2366},
 primaryClass = {astro-ph},
       adsurl = {https://ui.adsabs.harvard.edu/abs/2019ApJ...873..111I}
}

@ARTICLE{2015MNRAS.446..521S,
       author = {{Schaye}, Joop and {Crain}, Robert A. and {Bower}, Richard G. and {Furlong}, Michelle and {Schaller}, Matthieu and {Theuns}, Tom and {Dalla Vecchia}, Claudio and {Frenk}, Carlos S. and {McCarthy}, I.~G. and {Helly}, John C. and {Jenkins}, Adrian and {Rosas-Guevara}, Y.~M. and {White}, Simon D.~M. and {Baes}, Maarten and {Booth}, C.~M. and {Camps}, Peter and {Navarro}, Julio F. and {Qu}, Yan and {Rahmati}, Alireza and {Sawala}, Till and {Thomas}, Peter A. and {Trayford}, James},
        title = "{The EAGLE project: simulating the evolution and assembly of galaxies and their environments}",
      journal = {\mnras},
         year = 2015,
        month = jan,
       volume = {446},
       number = {1},
        pages = {521-554},
          doi = {10.1093/mnras/stu2058},
archivePrefix = {arXiv},
       eprint = {1407.7040},
 primaryClass = {astro-ph.GA},
       adsurl = {https://ui.adsabs.harvard.edu/abs/2015MNRAS.446..521S}
}

@ARTICLE{2018MNRAS.475..676S,
       author = {{Springel}, Volker and {Pakmor}, R{\"u}diger and {Pillepich}, Annalisa and {Weinberger}, Rainer and {Nelson}, Dylan and {Hernquist}, Lars and {Vogelsberger}, Mark and {Genel}, Shy and {Torrey}, Paul and {Marinacci}, Federico and {Naiman}, Jill},
        title = "{First results from the IllustrisTNG simulations: matter and galaxy clustering}",
      journal = {\mnras},
         year = 2018,
        month = mar,
       volume = {475},
       number = {1},
        pages = {676-698},
          doi = {10.1093/mnras/stx3304},
archivePrefix = {arXiv},
       eprint = {1707.03397},
 primaryClass = {astro-ph.GA},
       adsurl = {https://ui.adsabs.harvard.edu/abs/2018MNRAS.475..676S}
}

@ARTICLE{2023Petit,
       author = {{Petit}, Q. and {Ducourant}, C. and {Slezak}, E. and {Sluse}, D. and {Delchambre}, L.},
        title = "{Shape, alignment, and mass distribution of baryonic and dark-matter halos in one EAGLE simulation}",
      journal = {\aap},
         year = 2023,
        month = jan,
       volume = {669},
          eid = {A132},
        pages = {A132},
          doi = {10.1051/0004-6361/202244920},
archivePrefix = {arXiv},
       eprint = {2212.08880},
 primaryClass = {astro-ph.GA},
       adsurl = {https://ui.adsabs.harvard.edu/abs/2023A&A...669A.132P}
}

@ARTICLE{2005AJ....130.1535G,
       author = {{Graham}, Alister W. and {Driver}, Simon P. and {Petrosian}, Vah{\'e} and {Conselice}, Christopher J. and {Bershady}, Matthew A. and {Crawford}, Steven M. and {Goto}, Tomotsugu},
        title = "{Total Galaxy Magnitudes and Effective Radii from Petrosian Magnitudes and Radii}",
      journal = {\aj},
         year = 2005,
        month = oct,
       volume = {130},
       number = {4},
        pages = {1535-1544},
          doi = {10.1086/444475},
archivePrefix = {arXiv},
       eprint = {astro-ph/0504287},
 primaryClass = {astro-ph},
       adsurl = {https://ui.adsabs.harvard.edu/abs/2005AJ....130.1535G}
}

@ARTICLE{2025A&A...697A...1E,
       author = {{Euclid Collaboration} and {Mellier}, Y. and {Abdurro'uf} and {Acevedo Barroso}, J.~A. and {Ach{\'u}carro}, A. and {Adamek}, J. and {Adam}, R. and {Addison}, G.~E. and {Aghanim}, N. and {Aguena}, M. and {Ajani}, V. and {Akrami}, Y. and {Al-Bahlawan}, A. and {Alavi}, A. and {Albuquerque}, I.~S. and {Alestas}, G. and {Alguero}, G. and {Allaoui}, A. and {Allen}, S.~W. and {Allevato}, V. and {Alonso-Tetilla}, A.~V. and {Altieri}, B. and {Alvarez-Candal}, A. and {Alvi}, S. and {Amara}, A. and {Amendola}, L. and {Amiaux}, J. and {Andika}, I.~T. and {Andreon}, S. and {Andrews}, A. and {Angora}, G. and {Angulo}, R.~E. and {Annibali}, F. and {Anselmi}, A. and {Anselmi}, S. and {Arcari}, S. and {Archidiacono}, M. and {Aric{\`o}}, G. and {Arnaud}, M. and {Arnouts}, S. and {Asgari}, M. and {Asorey}, J. and {Atayde}, L. and {Atek}, H. and {Atrio-Barandela}, F. and {Aubert}, M. and {Aubourg}, E. and {Auphan}, T. and {Auricchio}, N. and {Aussel}, B. and {Aussel}, H. and {Avelino}, P.~P. and {Avgoustidis}, A. and {Avila}, S. and {Awan}, S. and {Azzollini}, R. and {Baccigalupi}, C. and {Bachelet}, E. and {Bacon}, D. and {Baes}, M. and {Bagley}, M.~B. and {Bahr-Kalus}, B. and {Balaguera-Antolinez}, A. and {Balbinot}, E. and {Balcells}, M. and {Baldi}, M. and {Baldry}, I. and {Balestra}, A. and {Ballardini}, M. and {Ballester}, O. and {Balogh}, M. and {Ba{\~n}ados}, E. and {Barbier}, R. and {Bardelli}, S. and {Baron}, M. and {Barreiro}, T. and {Barrena}, R. and {Barriere}, J.-C. and {Barros}, B.~J. and {Barthelemy}, A. and {Bartolo}, N. and {Basset}, A. and {Battaglia}, P. and {Battisti}, A.~J. and {Baugh}, C.~M. and {Baumont}, L. and {Bazzanini}, L. and {Beaulieu}, J.-P. and {Beckmann}, V. and {Belikov}, A.~N. and {Bel}, J. and {Bellagamba}, F. and {Bella}, M. and {Bellini}, E. and {Benabed}, K. and {Bender}, R. and {Benevento}, G. and {Bennett}, C.~L. and {Benson}, K. and {Bergamini}, P. and {Bermejo-Climent}, J.~R. and {Bernardeau}, F. and {Bertacca}, D. and {Berthe}, M. and {Berthier}, J. and {Bethermin}, M. and {Beutler}, F. and {Bevillon}, C. and {Bhargava}, S. and {Bhatawdekar}, R. and {Bianchi}, D. and {Bisigello}, L. and {Biviano}, A. and {Blake}, R.~P. and {Blanchard}, A. and {Blazek}, J. and {Blot}, L. and {Bosco}, A. and {Bodendorf}, C. and {Boenke}, T. and {B{\"o}hringer}, H. and {Boldrini}, P. and {Bolzonella}, M. and {Bonchi}, A. and {Bonici}, M. and {Bonino}, D. and {Bonino}, L. and {Bonvin}, C. and {Bon}, W. and {Booth}, J.~T. and {Borgani}, S. and {Borlaff}, A.~S. and {Borsato}, E. and {Bose}, B. and {Botticella}, M.~T. and {Boucaud}, A. and {Bouche}, F. and {Boucher}, J.~S. and {Boutigny}, D. and {Bouvard}, T. and {Bouwens}, R. and {Bouy}, H. and {Bowler}, R.~A.~A. and {Bozza}, V. and {Bozzo}, E. and {Branchini}, E. and {Brando}, G. and {Brau-Nogue}, S. and {Brekke}, P. and {Bremer}, M.~N. and {Brescia}, M. and {Breton}, M.-A. and {Brinchmann}, J. and {Brinckmann}, T. and {Brockley-Blatt}, C. and {Brodwin}, M. and {Brouard}, L. and {Brown}, M.~L. and {Bruton}, S. and {Bucko}, J. and {Buddelmeijer}, H. and {Buenadicha}, G. and {Buitrago}, F. and {Burger}, P. and {Burigana}, C. and {Busillo}, V. and {Busonero}, D. and {Cabanac}, R. and {Cabayol-Garcia}, L. and {Cagliari}, M.~S. and {Caillat}, A. and {Caillat}, L. and {Calabrese}, M. and {Calabro}, A. and {Calderone}, G. and {Calura}, F. and {Camacho Quevedo}, B. and {Camera}, S. and {Campos}, L. and {Ca{\~n}as-Herrera}, G. and {Candini}, G.~P. and {Cantiello}, M. and {Capobianco}, V. and {Cappellaro}, E. and {Cappelluti}, N. and {Cappi}, A. and {Caputi}, K.~I. and {Cara}, C. and {Carbone}, C. and {Cardone}, V.~F. and {Carella}, E. and {Carlberg}, R.~G. and {Carle}, M. and {Carminati}, L. and {Caro}, F. and {Carrasco}, J.~M. and {Carretero}, J. and {Carrilho}, P. and {Carron Duque}, J. and {Carry}, B.},
        title = "{Euclid: I. Overview of the Euclid mission}",
      journal = {\aap},
         year = 2025,
        month = may,
       volume = {697},
          eid = {A1},
        pages = {A1},
          doi = {10.1051/0004-6361/202450810},
archivePrefix = {arXiv},
       eprint = {2405.13491},
 primaryClass = {astro-ph.CO},
       adsurl = {https://ui.adsabs.harvard.edu/abs/2025A&A...697A...1E}
}

@ARTICLE{2013Krone-Martins,
       author = {{Krone-Martins}, A. and {Ducourant}, C. and {Teixeira}, R. and {Galluccio}, L. and {Gavras}, P. and {dos Anjos}, S. and {de Souza}, R.~E. and {Machado}, R.~E.~G. and {Le Campion}, J. -F.},
        title = "{Pushing the limits of the Gaia space mission by analyzing galaxy morphology}",
      journal = {\aap},
         year = 2013,
        month = aug,
       volume = {556},
          eid = {A102},
        pages = {A102},
          doi = {10.1051/0004-6361/201219697},
archivePrefix = {arXiv},
       eprint = {1307.5732},
 primaryClass = {astro-ph.IM},
       adsurl = {https://ui.adsabs.harvard.edu/abs/2013A&A...556A.102K}
}

@ARTICLE{2022A&A...667A.148G,
       author = {{Gaia Collaboration} and {Klioner}, S.~A. and {Lindegren}, L. and {Mignard}, F. and {Hern{\'a}ndez}, J. and {Ramos-Lerate}, M. and {Bastian}, U. and {Biermann}, M. and {Bombrun}, A. and {de Torres}, A. and {Gerlach}, E. and {Geyer}, R. and {Hilger}, T. and {Hobbs}, D. and {Lammers}, U.~L. and {McMillan}, P.~J. and {Steidelm{\"u}ller}, H. and {Teyssier}, D. and {Raiteri}, C.~M. and {Bartolom{\'e}}, S. and {Bernet}, M. and {Casta{\~n}eda}, J. and {Clotet}, M. and {Davidson}, M. and {Fabricius}, C. and {Garralda Torres}, N. and {Gonz{\'a}lez-Vidal}, J.~J. and {Portell}, J. and {Rowell}, N. and {Torra}, F. and {Torra}, J. and {Brown}, A.~G.~A. and {Vallenari}, A. and {Prusti}, T. and {de Bruijne}, J.~H.~J. and {Arenou}, F. and {Babusiaux}, C. and {Creevey}, O.~L. and {Ducourant}, C. and {Evans}, D.~W. and {Eyer}, L. and {Guerra}, R. and {Hutton}, A. and {Jordi}, C. and {Luri}, X. and {Panem}, C. and {Pourbaix}, D. and {Randich}, S. and {Sartoretti}, P. and {Soubiran}, C. and {Tanga}, P. and {Walton}, N.~A. and {Bailer-Jones}, C.~A.~L. and {Drimmel}, R. and {Jansen}, F. and {Katz}, D. and {Lattanzi}, M.~G. and {van Leeuwen}, F. and {Bakker}, J. and {Cacciari}, C. and {De Angeli}, F. and {Fouesneau}, M. and {Fr{\'e}mat}, Y. and {Galluccio}, L. and {Guerrier}, A. and {Heiter}, U. and {Masana}, E. and {Messineo}, R. and {Mowlavi}, N. and {Nicolas}, C. and {Nienartowicz}, K. and {Pailler}, F. and {Panuzzo}, P. and {Riclet}, F. and {Roux}, W. and {Seabroke}, G.~M. and {Sordo}, R. and {Th{\'e}venin}, F. and {Gracia-Abril}, G. and {Altmann}, M. and {Andrae}, R. and {Audard}, M. and {Bellas-Velidis}, I. and {Benson}, K. and {Berthier}, J. and {Blomme}, R. and {Burgess}, P.~W. and {Busonero}, D. and {Busso}, G. and {C{\'a}novas}, H. and {Carry}, B. and {Cellino}, A. and {Cheek}, N. and {Clementini}, G. and {Damerdji}, Y. and {de Teodoro}, P. and {Nu{\~n}ez Campos}, M. and {Delchambre}, L. and {Dell'Oro}, A. and {Esquej}, P. and {Fern{\'a}ndez-Hern{\'a}ndez}, J. and {Fraile}, E. and {Garabato}, D. and {Garc{\'\i}a-Lario}, P. and {Gosset}, E. and {Haigron}, R. and {Halbwachs}, J.-L. and {Hambly}, N.~C. and {Harrison}, D.~L. and {Hestroffer}, D. and {Hodgkin}, S.~T. and {Holl}, B. and {Jan{\ss}en}, K. and {Jevardat de Fombelle}, G. and {Jordan}, S. and {Krone-Martins}, A. and {Lanzafame}, A.~C. and {L{\"o}ffler}, W. and {Marchal}, O. and {Marrese}, P.~M. and {Moitinho}, A. and {Muinonen}, K. and {Osborne}, P. and {Pancino}, E. and {Pauwels}, T. and {Recio-Blanco}, A. and {Reyl{\'e}}, C. and {Riello}, M. and {Rimoldini}, L. and {Roegiers}, T. and {Rybizki}, J. and {Sarro}, L.~M. and {Siopis}, C. and {Smith}, M. and {Sozzetti}, A. and {Utrilla}, E. and {van Leeuwen}, M. and {Abbas}, U. and {{\'A}brah{\'a}m}, P. and {Abreu Aramburu}, A. and {Aerts}, C. and {Aguado}, J.~J. and {Ajaj}, M. and {Aldea-Montero}, F. and {Altavilla}, G. and {{\'A}lvarez}, M.~A. and {Alves}, J. and {Anderson}, R.~I. and {Anglada Varela}, E. and {Antoja}, T. and {Baines}, D. and {Baker}, S.~G. and {Balaguer-N{\'u}{\~n}ez}, L. and {Balbinot}, E. and {Balog}, Z. and {Barache}, C. and {Barbato}, D. and {Barros}, M. and {Barstow}, M.~A. and {Bassilana}, J.-L. and {Bauchet}, N. and {Becciani}, U. and {Bellazzini}, M. and {Berihuete}, A. and {Bertone}, S. and {Bianchi}, L. and {Binnenfeld}, A. and {Blanco-Cuaresma}, S. and {Boch}, T. and {Bossini}, D. and {Bouquillon}, S. and {Bragaglia}, A. and {Bramante}, L. and {Breedt}, E. and {Bressan}, A. and {Brouillet}, N. and {Brugaletta}, E. and {Bucciarelli}, B. and {Burlacu}, A. and {Butkevich}, A.~G. and {Buzzi}, R. and {Caffau}, E. and {Cancelliere}, R. and {Cantat-Gaudin}, T. and {Carballo}, R. and {Carlucci}, T. and {Carnerero}, M.~I. and {Carrasco}, J.~M. and {Casamiquela}, L. and {Castellani}, M. and {Castro-Ginard}, A. and {Chaoul}, L. and {Charlot}, P. and {Chemin}, L. and {Chiaramida}, V. and {Chiavassa}, A. and {Chornay}, N. and {Comoretto}, G. and {Contursi}, G. and {Cooper}, W.~J.},
        title = "{Gaia Early Data Release 3. The celestial reference frame (Gaia-CRF3)}",
      journal = {\aap},
         year = 2022,
        month = nov,
       volume = {667},
          eid = {A148},
        pages = {A148},
          doi = {10.1051/0004-6361/202243483},
archivePrefix = {arXiv},
       eprint = {2204.12574},
 primaryClass = {astro-ph.IM},
       adsurl = {https://ui.adsabs.harvard.edu/abs/2022A&A...667A.148G}
}

@ARTICLE{2023RNAAS...7..190W,
       author = {{Wu}, Qiaoya and {Shen}, Yue},
        title = "{Improved Redshifts for DESI EDR Quasars}",
      journal = {Research Notes of the American Astronomical Society},
         year = 2023,
        month = sep,
       volume = {7},
       number = {9},
          eid = {190},
        pages = {190},
          doi = {10.3847/2515-5172/acf580},
archivePrefix = {arXiv},
       eprint = {2308.15586},
 primaryClass = {astro-ph.GA},
       adsurl = {https://ui.adsabs.harvard.edu/abs/2023RNAAS...7..190W}
}

@ARTICLE{2024MNRAS.535.2092E,
       author = {{Eltvedt}, Alice M. and {Shanks}, T. and {Metcalfe}, N. and {Ansarinejad}, B. and {Barrientos}, L.~F. and {Murphy}, D.~N.~A. and {Alexander}, D.~M.},
        title = "{The VST ATLAS Quasar Survey - II. Halo mass profiles of galaxies, LRGs and galaxy clusters via quasar and CMB lensing}",
      journal = {\mnras},
         year = 2024,
        month = dec,
       volume = {535},
       number = {3},
        pages = {2092-2104},
          doi = {10.1093/mnras/stae2466},
archivePrefix = {arXiv},
       eprint = {2410.23341},
 primaryClass = {astro-ph.CO},
       adsurl = {https://ui.adsabs.harvard.edu/abs/2024MNRAS.535.2092E}
}

@ARTICLE{2024ApJ...964...69S,
       author = {{Storey-Fisher}, Kate and {Hogg}, David W. and {Rix}, Hans-Walter and {Eilers}, Anna-Christina and {Fabbian}, Giulio and {Blanton}, Michael R. and {Alonso}, David},
        title = "{Quaia, the Gaia-unWISE Quasar Catalog: An All-sky Spectroscopic Quasar Sample}",
      journal = {\apj},
         year = 2024,
        month = mar,
       volume = {964},
       number = {1},
          eid = {69},
        pages = {69},
          doi = {10.3847/1538-4357/ad1328},
archivePrefix = {arXiv},
       eprint = {2306.17749},
 primaryClass = {astro-ph.GA},
       adsurl = {https://ui.adsabs.harvard.edu/abs/2024ApJ...964...69S}
}

@ARTICLE{2015PASA...32...10F,
       author = {{Flesch}, Eric W.},
        title = "{The Half Million Quasars (HMQ) Catalogue}",
      journal = {\pasa},
         year = 2015,
        month = mar,
       volume = {32},
          eid = {e010},
        pages = {e010},
          doi = {10.1017/pasa.2015.10},
archivePrefix = {arXiv},
       eprint = {1502.06303},
 primaryClass = {astro-ph.GA},
       adsurl = {https://ui.adsabs.harvard.edu/abs/2015PASA...32...10F}
}

@ARTICLE{2019MNRAS.489.4741S,
       author = {{Shu}, Yiping and {Koposov}, Sergey E. and {Evans}, N. Wyn and {Belokurov}, Vasily and {McMahon}, Richard G. and {Auger}, Matthew W. and {Lemon}, Cameron A.},
        title = "{Catalogues of active galactic nuclei from Gaia and unWISE data}",
      journal = {\mnras},
         year = 2019,
        month = nov,
       volume = {489},
       number = {4},
        pages = {4741-4759},
          doi = {10.1093/mnras/stz2487},
archivePrefix = {arXiv},
       eprint = {1909.02010},
 primaryClass = {astro-ph.GA},
       adsurl = {https://ui.adsabs.harvard.edu/abs/2019MNRAS.489.4741S}
}

@ARTICLE{2023ApJ...944..107C,
       author = {{Chaussidon}, Edmond and {Y{\`e}che}, Christophe and {Palanque-Delabrouille}, Nathalie and {Alexander}, David M. and {Yang}, Jinyi and {Ahlen}, Steven and {Bailey}, Stephen and {Brooks}, David and {Cai}, Zheng and {Chabanier}, Sol{\`e}ne and {Davis}, Tamara M. and {Dawson}, Kyle and {de laMacorra}, Axel and {Dey}, Arjun and {Dey}, Biprateep and {Eftekharzadeh}, Sarah and {Eisenstein}, Daniel J. and {Fanning}, Kevin and {Font-Ribera}, Andreu and {Gazta{\~n}aga}, Enrique and {A Gontcho}, Satya Gontcho and {Gonzalez-Morales}, Alma X. and {Guy}, Julien and {Herrera-Alcantar}, Hiram K. and {Honscheid}, Klaus and {Ishak}, Mustapha and {Jiang}, Linhua and {Juneau}, Stephanie and {Kehoe}, Robert and {Kisner}, Theodore and {Kov{\'a}cs}, Andras and {Kremin}, Anthony and {Lan}, Ting-Wen and {Landriau}, Martin and {Le Guillou}, Laurent and {Levi}, Michael E. and {Magneville}, Christophe and {Martini}, Paul and {Meisner}, Aaron M. and {Moustakas}, John and {Mu{\~n}oz-Guti{\'e}rrez}, Andrea and {Myers}, Adam D. and {Newman}, Jeffrey A. and {Nie}, Jundan and {Percival}, Will J. and {Poppett}, Claire and {Prada}, Francisco and {Raichoor}, Anand and {Ravoux}, Corentin and {Ross}, Ashley J. and {Schlafly}, Edward and {Schlegel}, David and {Tan}, Ting and {Tarl{\'e}}, Gregory and {Zhou}, Rongpu and {Zhou}, Zhimin and {Zou}, Hu},
        title = "{Target Selection and Validation of DESI Quasars}",
      journal = {\apj},
         year = 2023,
        month = feb,
       volume = {944},
       number = {1},
          eid = {107},
        pages = {107},
          doi = {10.3847/1538-4357/acb3c2},
archivePrefix = {arXiv},
       eprint = {2208.08511},
 primaryClass = {astro-ph.CO},
       adsurl = {https://ui.adsabs.harvard.edu/abs/2023ApJ...944..107C}
}

@ARTICLE{2019Suh,
       author = {{Suh}, Hyewon and {Civano}, Francesca and {Hasinger}, G{\"u}nther and {Lusso}, Elisabeta and {Marchesi}, Stefano and {Schulze}, Andreas and {Onodera}, Masato and {Rosario}, David J. and {Sanders}, David B.},
        title = "{Multi-wavelength Properties of Type 1 and Type 2 AGN Host Galaxies in the Chandra-COSMOS Legacy Survey}",
      journal = {\apj},
         year = 2019,
        month = feb,
       volume = {872},
       number = {2},
          eid = {168},
        pages = {168},
          doi = {10.3847/1538-4357/ab01fb},
archivePrefix = {arXiv},
       eprint = {1902.03244},
 primaryClass = {astro-ph.GA},
       adsurl = {https://ui.adsabs.harvard.edu/abs/2019ApJ...872..168S}
}

@ARTICLE{2018Skipper,
       author = {{Skipper}, Chris J. and {Browne}, Ian W.~A.},
        title = "{Spatially offset AGN candidates in the CLASS survey}",
      journal = {\mnras},
         year = 2018,
        month = apr,
       volume = {475},
       number = {4},
        pages = {5179-5193},
          doi = {10.1093/mnras/sty114},
archivePrefix = {arXiv},
       eprint = {1801.03456},
 primaryClass = {astro-ph.GA},
       adsurl = {https://ui.adsabs.harvard.edu/abs/2018MNRAS.475.5179S}
}

@INPROCEEDINGS{Aladin2014ASPC..485..277B,
       author = {{Boch}, T. and {Fernique}, P.},
        title = "{Aladin Lite: Embed your Sky in the Browser}",
    booktitle = {Astronomical Data Analysis Software and Systems XXIII},
         year = 2014,
       editor = {{Manset}, N. and {Forshay}, P.},
       series = {Astronomical Society of the Pacific Conference Series},
       volume = {485},
        month = may,
        pages = {277},
       adsurl = {https://ui.adsabs.harvard.edu/abs/2014ASPC..485..277B}
}

@ARTICLE{Aladin2000A&AS..143...33B,
       author = {{Bonnarel}, F. and {Fernique}, P. and {Bienaym{\'e}}, O. and {Egret}, D. and {Genova}, F. and {Louys}, M. and {Ochsenbein}, F. and {Wenger}, M. and {Bartlett}, J.~G.},
        title = "{The ALADIN interactive sky atlas. A reference tool for identification of astronomical sources}",
      journal = {\aaps},
         year = 2000,
        month = apr,
       volume = {143},
        pages = {33-40},
          doi = {10.1051/aas:2000331},
       adsurl = {https://ui.adsabs.harvard.edu/abs/2000A&AS..143...33B}
}

@ARTICLE{2023OJAp....6E..49F,
       author = {{Flesch}, Eric Wim},
        title = "{The Million Quasars (Milliquas) Catalogue, v8}",
      journal = {The Open Journal of Astrophysics},
         year = 2023,
        month = dec,
       volume = {6},
          eid = {49},
        pages = {49},
          doi = {10.21105/astro.2308.01505},
archivePrefix = {arXiv},
       eprint = {2308.01505},
 primaryClass = {astro-ph.GA},
       adsurl = {https://ui.adsabs.harvard.edu/abs/2023OJAp....6E..49F}
}

@ARTICLE{2023A&A...674A..41G,
       author = {{Gaia Collaboration} and {Bailer-Jones}, C.~A.~L. and {Teyssier}, D. and {Delchambre}, L. and {Ducourant}, C. and {Garabato}, D. and {Hatzidimitriou}, D. and {Klioner}, S.~A. and {Rimoldini}, L. and {Bellas-Velidis}, I. and {Carballo}, R. and {Carnerero}, M.~I. and {Diener}, C. and {Fouesneau}, M. and {Galluccio}, L. and {Gavras}, P. and {Krone-Martins}, A. and {Raiteri}, C.~M. and {Teixeira}, R. and {Brown}, A.~G.~A. and {Vallenari}, A. and {Prusti}, T. and {de Bruijne}, J.~H.~J. and {Arenou}, F. and {Babusiaux}, C. and {Biermann}, M. and {Creevey}, O.~L. and {Evans}, D.~W. and {Eyer}, L. and {Guerra}, R. and {Hutton}, A. and {Jordi}, C. and {Lammers}, U.~L. and {Lindegren}, L. and {Luri}, X. and {Mignard}, F. and {Panem}, C. and {Pourbaix}, D. and {Randich}, S. and {Sartoretti}, P. and {Soubiran}, C. and {Tanga}, P. and {Walton}, N.~A. and {Bastian}, U. and {Drimmel}, R. and {Jansen}, F. and {Katz}, D. and {Lattanzi}, M.~G. and {van Leeuwen}, F. and {Bakker}, J. and {Cacciari}, C. and {Casta{\~n}eda}, J. and {De Angeli}, F. and {Fabricius}, C. and {Fr{\'e}mat}, Y. and {Guerrier}, A. and {Heiter}, U. and {Masana}, E. and {Messineo}, R. and {Mowlavi}, N. and {Nicolas}, C. and {Nienartowicz}, K. and {Pailler}, F. and {Panuzzo}, P. and {Riclet}, F. and {Roux}, W. and {Seabroke}, G.~M. and {Sordo}, R. and {Th{\'e}venin}, F. and {Gracia-Abril}, G. and {Portell}, J. and {Altmann}, M. and {Andrae}, R. and {Audard}, M. and {Benson}, K. and {Berthier}, J. and {Blomme}, R. and {Burgess}, P.~W. and {Busonero}, D. and {Busso}, G. and {C{\'a}novas}, H. and {Carry}, B. and {Cellino}, A. and {Cheek}, N. and {Clementini}, G. and {Damerdji}, Y. and {Davidson}, M. and {de Teodoro}, P. and {Nu{\~n}ez Campos}, M. and {Dell'Oro}, A. and {Esquej}, P. and {Fern{\'a}ndez-Hern{\'a}ndez}, J. and {Fraile}, E. and {Garc{\'\i}a-Lario}, P. and {Gosset}, E. and {Haigron}, R. and {Halbwachs}, J.-L. and {Hambly}, N.~C. and {Harrison}, D.~L. and {Hern{\'a}ndez}, J. and {Hestroffer}, D. and {Hodgkin}, S.~T. and {Holl}, B. and {Jan{\ss}en}, K. and {Jevardat de Fombelle}, G. and {Jordan}, S. and {Lanzafame}, A.~C. and {L{\"o}ffler}, W. and {Marchal}, O. and {Marrese}, P.~M. and {Moitinho}, A. and {Muinonen}, K. and {Osborne}, P. and {Pancino}, E. and {Pauwels}, T. and {Recio-Blanco}, A. and {Reyl{\'e}}, C. and {Riello}, M. and {Roegiers}, T. and {Rybizki}, J. and {Sarro}, L.~M. and {Siopis}, C. and {Smith}, M. and {Sozzetti}, A. and {Utrilla}, E. and {van Leeuwen}, M. and {Abbas}, U. and {{\'A}brah{\'a}m}, P. and {Abreu Aramburu}, A. and {Aerts}, C. and {Aguado}, J.~J. and {Ajaj}, M. and {Aldea-Montero}, F. and {Altavilla}, G. and {{\'A}lvarez}, M.~A. and {Alves}, J. and {Anderson}, R.~I. and {Anglada Varela}, E. and {Antoja}, T. and {Baines}, D. and {Baker}, S.~G. and {Balaguer-N{\'u}{\~n}ez}, L. and {Balbinot}, E. and {Balog}, Z. and {Barache}, C. and {Barbato}, D. and {Barros}, M. and {Barstow}, M.~A. and {Bartolom{\'e}}, S. and {Bassilana}, J.-L. and {Bauchet}, N. and {Becciani}, U. and {Bellazzini}, M. and {Berihuete}, A. and {Bernet}, M. and {Bertone}, S. and {Bianchi}, L. and {Binnenfeld}, A. and {Blanco-Cuaresma}, S. and {Boch}, T. and {Bombrun}, A. and {Bossini}, D. and {Bouquillon}, S. and {Bragaglia}, A. and {Bramante}, L. and {Breedt}, E. and {Bressan}, A. and {Brouillet}, N. and {Brugaletta}, E. and {Bucciarelli}, B. and {Burlacu}, A. and {Butkevich}, A.~G. and {Buzzi}, R. and {Caffau}, E. and {Cancelliere}, R. and {Cantat-Gaudin}, T. and {Carlucci}, T. and {Carrasco}, J.~M. and {Casamiquela}, L. and {Castellani}, M. and {Castro-Ginard}, A. and {Chaoul}, L. and {Charlot}, P. and {Chemin}, L. and {Chiaramida}, V. and {Chiavassa}, A. and {Chornay}, N. and {Comoretto}, G. and {Contursi}, G. and {Cooper}, W.~J. and {Cornez}, T. and {Cowell}, S. and {Crifo}, F. and {Cropper}, M. and {Crosta}, M. and {Crowley}, C. and {Dafonte}, C. and {Dapergolas}, A. and {David}, P. and {de Laverny}, P.},
        title = "{Gaia Data Release 3. The extragalactic content}",
      journal = {\aap},
         year = 2023,
        month = jun,
       volume = {674},
          eid = {A41},
        pages = {A41},
          doi = {10.1051/0004-6361/202243232},
archivePrefix = {arXiv},
       eprint = {2206.05681},
 primaryClass = {astro-ph.GA},
       adsurl = {https://ui.adsabs.harvard.edu/abs/2023A&A...674A..41G}
}

@ARTICLE{2014deSouza,
       author = {{de Souza}, R.~E. and {Krone-Martins}, A. and {dos Anjos}, S. and {Ducourant}, C. and {Teixeira}, R.},
        title = "{Detection of galaxies with Gaia}",
      journal = {\aap},
         year = 2014,
        month = aug,
       volume = {568},
          eid = {A124},
        pages = {A124},
          doi = {10.1051/0004-6361/201423514},
archivePrefix = {arXiv},
       eprint = {1404.4521},
 primaryClass = {astro-ph.GA},
       adsurl = {https://ui.adsabs.harvard.edu/abs/2014A&A...568A.124D}
}

@ARTICLE{2018Assef,
       author = {{Assef}, R.~J. and {Stern}, D. and {Noirot}, G. and {Jun}, H.~D. and {Cutri}, R.~M. and {Eisenhardt}, P.~R.~M.},
        title = "{The WISE AGN Catalog}",
      journal = {\apjs},
         year = 2018,
        month = feb,
       volume = {234},
       number = {2},
          eid = {23},
        pages = {23},
          doi = {10.3847/1538-4365/aaa00a},
archivePrefix = {arXiv},
       eprint = {1706.09901},
 primaryClass = {astro-ph.GA},
       adsurl = {https://ui.adsabs.harvard.edu/abs/2018ApJS..234...23A}
}

@ARTICLE{2015deBruijne,
       author = {{de Bruijne}, J.~H.~J. and {Allen}, M. and {Azaz}, S. and {Krone-Martins}, A. and {Prod'homme}, T. and {Hestroffer}, D.},
        title = "{Detecting stars, galaxies, and asteroids with Gaia}",
      journal = {\aap},
         year = 2015,
        month = apr,
       volume = {576},
          eid = {A74},
        pages = {A74},
          doi = {10.1051/0004-6361/201424018},
archivePrefix = {arXiv},
       eprint = {1502.00454},
 primaryClass = {astro-ph.IM},
       adsurl = {https://ui.adsabs.harvard.edu/abs/2015A&A...576A..74D}
}

@article{EDR3-DPACP-130,
author = {{Gaia Collaboration} and {Brown}, A.~G.~A. and {Vallenari}, A. and {Prusti}, T. and {de Bruijne}, J.~H.~J. and {Babusiaux}, C. and {Biermann}, M. and {Creevey}, O.~L. and {Evans}, D.~W. and {Eyer}, L. and {Hutton}, A. and {Jansen}, F. and {Jordi}, C. and {Klioner}, S.~A. and {Lammers}, U. and {Lindegren}, L. and {Luri}, X. and {Mignard}, F. and {Panem}, C. and {Pourbaix}, D. and {Randich}, S. and {Sartoretti}, P. and {Soubiran}, C. and {Walton}, N.~A. and {Arenou}, F. and {Bailer-Jones}, C.~A.~L. and {Bastian}, U. and {Cropper}, M. and {Drimmel}, R. and {Katz}, D. and {Lattanzi}, M.~G. and {van Leeuwen}, F. and et al.},
title = "{Gaia Early Data Release 3. Summary of the contents and survey properties}",
journal = {\aap},
year = 2021,
month = may,
volume = {649},
eid = {A1},
pages = {A1},
doi = {10.1051/0004-6361/202039657},
archivePrefix = {arXiv},
eprint = {2012.01533},
primaryClass = {astro-ph.GA},
adsurl = {https://ui.adsabs.harvard.edu/abs/2021A&A...649A...1G}
}

@ARTICLE{DR3-DPACP-153,
	author = {{Ducourant}, C. and {Krone-Martins}, A. and {Galluccio}, L. and {Teixeira}, R. and {Le Campion}, J. -F. and {et al.}},
	title = "{Gaia Data Release 3. Surface brightness profiles of galaxies and host galaxies of quasars}",
	journal = {\aap},
	year = 2023,
	month = jun,
	volume = {674},
	eid = {A11},
	pages = {A11},
	doi = {10.1051/0004-6361/202243798},
	archivePrefix = {arXiv},
	eprint = {2206.14491},
	primaryClass = {astro-ph.GA},
	adsurl = {https://ui.adsabs.harvard.edu/abs/2023A&A...674A..11D}
}

@ARTICLE{2016Prusti,
       author = {{Gaia Collaboration} and {Prusti}, T. and {de Bruijne}, J.~H.~J. and {Brown}, A.~G.~A. and {Vallenari}, A. and {Babusiaux}, C. and {Bailer-Jones}, C.~A.~L. and {Bastian}, U. and {Biermann}, M. and {Evans}, D.~W. and {Eyer}, L. and {Jansen}, F. and {Jordi}, C. and {Klioner}, S.~A. and {Lammers}, U. and {Lindegren}, L. and {Luri}, X. and {Mignard}, F. and {Milligan}, D.~J. and {Panem}, C. and {Poinsignon}, V. and {Pourbaix}, D. and {Randich}, S. and {Sarri}, G. and {Sartoretti}, P. and {Siddiqui}, H.~I. and {Soubiran}, C. and {Valette}, V. and {van Leeuwen}, F. and {Walton}, N.~A. and {Aerts}, C. and {Arenou}, F. and {Cropper}, M. and {Drimmel}, R. and {H{\o}g}, E. and {Katz}, D. and {Lattanzi}, M.~G. and {O'Mullane}, W. and {Grebel}, E.~K. and {Holland}, A.~D. and {Huc}, C. and {Passot}, X. and {Bramante}, L. and {Cacciari}, C. and {Casta{\~n}eda}, J. and {Chaoul}, L. and {Cheek}, N. and {De Angeli}, F. and {Fabricius}, C. and {Guerra}, R. and {Hern{\'a}ndez}, J. and {Jean-Antoine-Piccolo}, A. and {Masana}, E. and {Messineo}, R. and {Mowlavi}, N. and {Nienartowicz}, K. and {Ord{\'o}{\~n}ez-Blanco}, D. and {Panuzzo}, P. and {Portell}, J. and {Richards}, P.~J. and {Riello}, M. and {Seabroke}, G.~M. and {Tanga}, P. and {Th{\'e}venin}, F. and {Torra}, J. and {Els}, S.~G. and {Gracia-Abril}, G. and {Comoretto}, G. and {Garcia-Reinaldos}, M. and {Lock}, T. and {Mercier}, E. and {Altmann}, M. and {Andrae}, R. and {Astraatmadja}, T.~L. and {Bellas-Velidis}, I. and {Benson}, K. and {Berthier}, J. and {Blomme}, R. and {Busso}, G. and {Carry}, B. and {Cellino}, A. and {Clementini}, G. and {Cowell}, S. and {Creevey}, O. and {Cuypers}, J. and {Davidson}, M. and {De Ridder}, J. and {de Torres}, A. and {Delchambre}, L. and {Dell'Oro}, A. and {Ducourant}, C. and {Fr{\'e}mat}, Y. and {Garc{\'\i}a-Torres}, M. and {Gosset}, E. and {Halbwachs}, J. -L. and {Hambly}, N.~C. and {Harrison}, D.~L. and {Hauser}, M. and {Hestroffer}, D. and {Hodgkin}, S.~T. and {Huckle}, H.~E. and {Hutton}, A. and {Jasniewicz}, G. and {Jordan}, S. and {Kontizas}, M. and {Korn}, A.~J. and {Lanzafame}, A.~C. and {Manteiga}, M. and {Moitinho}, A. and {Muinonen}, K. and {Osinde}, J. and {Pancino}, E. and {Pauwels}, T. and {Petit}, J. -M. and {Recio-Blanco}, A. and {Robin}, A.~C. and {Sarro}, L.~M. and {Siopis}, C. and {Smith}, M. and {Smith}, K.~W. and {Sozzetti}, A. and {Thuillot}, W. and {van Reeven}, W. and {Viala}, Y. and {Abbas}, U. and {Abreu Aramburu}, A. and {Accart}, S. and {Aguado}, J.~J. and {Allan}, P.~M. and {Allasia}, W. and {Altavilla}, G. and {{\'A}lvarez}, M.~A. and {Alves}, J. and {Anderson}, R.~I. and {Andrei}, A.~H. and {Anglada Varela}, E. and {Antiche}, E. and {Antoja}, T. and {Ant{\'o}n}, S. and {Arcay}, B. and {Atzei}, A. and {Ayache}, L. and {Bach}, N. and {Baker}, S.~G. and {Balaguer-N{\'u}{\~n}ez}, L. and {Barache}, C. and {Barata}, C. and {Barbier}, A. and {Barblan}, F. and {Baroni}, M. and {Barrado y Navascu{\'e}s}, D. and {Barros}, M. and {Barstow}, M.~A. and {Becciani}, U. and {Bellazzini}, M. and {Bellei}, G. and {Bello Garc{\'\i}a}, A. and {Belokurov}, V. and {Bendjoya}, P. and {Berihuete}, A. and {Bianchi}, L. and {Bienaym{\'e}}, O. and {Billebaud}, F. and {Blagorodnova}, N. and {Blanco-Cuaresma}, S. and {Boch}, T. and {Bombrun}, A. and {Borrachero}, R. and {Bouquillon}, S. and {Bourda}, G. and {Bouy}, H. and {Bragaglia}, A. and {Breddels}, M.~A. and {Brouillet}, N. and {Br{\"u}semeister}, T. and {Bucciarelli}, B. and {Budnik}, F. and {Burgess}, P. and {Burgon}, R. and {Burlacu}, A. and {Busonero}, D. and {Buzzi}, R. and {Caffau}, E. and {Cambras}, J. and {Campbell}, H. and {Cancelliere}, R. and {Cantat-Gaudin}, T. and {Carlucci}, T. and {Carrasco}, J.~M. and {Castellani}, M. and {Charlot}, P. and {Charnas}, J. and {Charvet}, P. and {Chassat}, F. and {Chiavassa}, A. and {Clotet}, M. and {Cocozza}, G. and {Collins}, R.~S. and {Collins}, P. and {Costigan}, G. and {Crifo}, F. and {Cross}, N.~J.~G. and {Crosta}, M. and {Crowley}, C. and {Dafonte}, C. and {Damerdji}, Y. and {Dapergolas}, A. and {David}, P. and {David}, M. and {De Cat}, P. and {de Felice}, F. and {de Laverny}, P. and {De Luise}, F. and {De March}, R. and {de Martino}, D. and {de Souza}, R. and {Debosscher}, J. and {del Pozo}, E. and {Delbo}, M. and {Delgado}, A. and {Delgado}, H.~E. and {di Marco}, F. and {Di Matteo}, P. and {Diakite}, S. and {Distefano}, E. and {Dolding}, C. and {Dos Anjos}, S. and {Drazinos}, P. and {Dur{\'a}n}, J. and {Dzigan}, Y. and {Ecale}, E. and {Edvardsson}, B. and {Enke}, H. and {Erdmann}, M. and {Escolar}, D. and {Espina}, M. and {Evans}, N.~W. and {Eynard Bontemps}, G. and {Fabre}, C. and {Fabrizio}, M. and {Faigler}, S. and {Falc{\~a}o}, A.~J. and {Farr{\`a}s Casas}, M. and {Faye}, F. and {Federici}, L. and {Fedorets}, G. and {Fern{\'a}ndez-Hern{\'a}ndez}, J. and {Fernique}, P. and {Fienga}, A. and {Figueras}, F. and {Filippi}, F. and {Findeisen}, K. and {Fonti}, A. and {Fouesneau}, M. and {Fraile}, E. and {Fraser}, M. and {Fuchs}, J. and {Furnell}, R. and {Gai}, M. and {Galleti}, S. and {Galluccio}, L. and {Garabato}, D. and {Garc{\'\i}a-Sedano}, F. and {Gar{\'e}}, P. and {Garofalo}, A. and {Garralda}, N. and {Gavras}, P. and {Gerssen}, J. and {Geyer}, R. and {Gilmore}, G. and {Girona}, S. and {Giuffrida}, G. and {Gomes}, M. and {Gonz{\'a}lez-Marcos}, A. and {Gonz{\'a}lez-N{\'u}{\~n}ez}, J. and {Gonz{\'a}lez-Vidal}, J.~J. and {Granvik}, M. and {Guerrier}, A. and {Guillout}, P. and {Guiraud}, J. and {G{\'u}rpide}, A. and {Guti{\'e}rrez-S{\'a}nchez}, R. and {Guy}, L.~P. and {Haigron}, R. and {Hatzidimitriou}, D. and {Haywood}, M. and {Heiter}, U. and {Helmi}, A. and {Hobbs}, D. and {Hofmann}, W. and {Holl}, B. and {Holland}, G. and {Hunt}, J.~A.~S. and {Hypki}, A. and {Icardi}, V. and {Irwin}, M. and {Jevardat de Fombelle}, G. and {Jofr{\'e}}, P. and {Jonker}, P.~G. and {Jorissen}, A. and {Julbe}, F. and {Karampelas}, A. and {Kochoska}, A. and {Kohley}, R. and {Kolenberg}, K. and {Kontizas}, E. and {Koposov}, S.~E. and {Kordopatis}, G. and {Koubsky}, P. and {Kowalczyk}, A. and {Krone-Martins}, A. and {Kudryashova}, M. and {Kull}, I. and {Bachchan}, R.~K. and {Lacoste-Seris}, F. and {Lanza}, A.~F. and {Lavigne}, J. -B. and {Le Poncin-Lafitte}, C. and {Lebreton}, Y. and {Lebzelter}, T. and {Leccia}, S. and {Leclerc}, N. and {Lecoeur-Taibi}, I. and {Lemaitre}, V. and {Lenhardt}, H. and {Leroux}, F. and {Liao}, S. and {Licata}, E. and {Lindstr{\o}m}, H.~E.~P. and {Lister}, T.~A. and {Livanou}, E. and {Lobel}, A. and {L{\"o}ffler}, W. and {L{\'o}pez}, M. and {Lopez-Lozano}, A. and {Lorenz}, D. and {Loureiro}, T. and {MacDonald}, I. and {Magalh{\~a}es Fernandes}, T. and {Managau}, S. and {Mann}, R.~G. and {Mantelet}, G. and {Marchal}, O. and {Marchant}, J.~M. and {Marconi}, M. and {Marie}, J. and {Marinoni}, S. and {Marrese}, P.~M. and {Marschalk{\'o}}, G. and {Marshall}, D.~J. and {Mart{\'\i}n-Fleitas}, J.~M. and {Martino}, M. and {Mary}, N. and {Matijevi{\v{c}}}, G. and {Mazeh}, T. and {McMillan}, P.~J. and {Messina}, S. and {Mestre}, A. and {Michalik}, D. and {Millar}, N.~R. and {Miranda}, B.~M.~H. and {Molina}, D. and {Molinaro}, R. and {Molinaro}, M. and {Moln{\'a}r}, L. and {Moniez}, M. and {Montegriffo}, P. and {Monteiro}, D. and {Mor}, R. and {Mora}, A. and {Morbidelli}, R. and {Morel}, T. and {Morgenthaler}, S. and {Morley}, T. and {Morris}, D. and {Mulone}, A.~F. and {Muraveva}, T. and {Musella}, I. and {Narbonne}, J. and {Nelemans}, G. and {Nicastro}, L. and {Noval}, L. and {Ord{\'e}novic}, C. and {Ordieres-Mer{\'e}}, J. and {Osborne}, P. and {Pagani}, C. and {Pagano}, I. and {Pailler}, F. and {Palacin}, H. and {Palaversa}, L. and {Parsons}, P. and {Paulsen}, T. and {Pecoraro}, M. and {Pedrosa}, R. and {Pentik{\"a}inen}, H. and {Pereira}, J. and {Pichon}, B. and {Piersimoni}, A.~M. and {Pineau}, F. -X. and {Plachy}, E. and {Plum}, G. and {Poujoulet}, E. and {Pr{\v{s}}a}, A. and {Pulone}, L. and {Ragaini}, S. and {Rago}, S. and {Rambaux}, N. and {Ramos-Lerate}, M. and {Ranalli}, P. and {Rauw}, G. and {Read}, A. and {Regibo}, S. and {Renk}, F. and {Reyl{\'e}}, C. and {Ribeiro}, R.~A. and {Rimoldini}, L. and {Ripepi}, V. and {Riva}, A. and {Rixon}, G. and {Roelens}, M. and {Romero-G{\'o}mez}, M. and {Rowell}, N. and {Royer}, F. and {Rudolph}, A. and {Ruiz-Dern}, L. and {Sadowski}, G. and {Sagrist{\`a} Sell{\'e}s}, T. and {Sahlmann}, J. and {Salgado}, J. and {Salguero}, E. and {Sarasso}, M. and {Savietto}, H. and {Schnorhk}, A. and {Schultheis}, M. and {Sciacca}, E. and {Segol}, M. and {Segovia}, J.~C. and {Segransan}, D. and {Serpell}, E. and {Shih}, I. -C. and {Smareglia}, R. and {Smart}, R.~L. and {Smith}, C. and {Solano}, E. and {Solitro}, F. and {Sordo}, R. and {Soria Nieto}, S. and {Souchay}, J. and {Spagna}, A. and {Spoto}, F. and {Stampa}, U. and {Steele}, I.~A. and {Steidelm{\"u}ller}, H. and {Stephenson}, C.~A. and {Stoev}, H. and {Suess}, F.~F. and {S{\"u}veges}, M. and {Surdej}, J. and {Szabados}, L. and {Szegedi-Elek}, E. and {Tapiador}, D. and {Taris}, F. and {Tauran}, G. and {Taylor}, M.~B. and {Teixeira}, R. and {Terrett}, D. and {Tingley}, B. and {Trager}, S.~C. and {Turon}, C. and {Ulla}, A. and {Utrilla}, E. and {Valentini}, G. and {van Elteren}, A. and {Van Hemelryck}, E. and {van Leeuwen}, M. and {Varadi}, M. and {Vecchiato}, A. and {Veljanoski}, J. and {Via}, T. and {Vicente}, D. and {Vogt}, S. and {Voss}, H. and {Votruba}, V. and {Voutsinas}, S. and {Walmsley}, G. and {Weiler}, M. and {Weingrill}, K. and {Werner}, D. and {Wevers}, T. and {Whitehead}, G. and {Wyrzykowski}, {\L}. and {Yoldas}, A. and {{\v{Z}}erjal}, M. and {Zucker}, S. and {Zurbach}, C. and {Zwitter}, T. and {Alecu}, A. and {Allen}, M. and {Allende Prieto}, C. and {Amorim}, A. and {Anglada-Escud{\'e}}, G. and {Arsenijevic}, V. and {Azaz}, S. and {Balm}, P. and {Beck}, M. and {Bernstein}, H. -H. and {Bigot}, L. and {Bijaoui}, A. and {Blasco}, C. and {Bonfigli}, M. and {Bono}, G. and {Boudreault}, S. and {Bressan}, A. and {Brown}, S. and {Brunet}, P. -M. and {Bunclark}, P. and {Buonanno}, R. and {Butkevich}, A.~G. and {Carret}, C. and {Carrion}, C. and {Chemin}, L. and {Ch{\'e}reau}, F. and {Corcione}, L. and {Darmigny}, E. and {de Boer}, K.~S. and {de Teodoro}, P. and {de Zeeuw}, P.~T. and {Delle Luche}, C. and {Domingues}, C.~D. and {Dubath}, P. and {Fodor}, F. and {Fr{\'e}zouls}, B. and {Fries}, A. and {Fustes}, D. and {Fyfe}, D. and {Gallardo}, E. and {Gallegos}, J. and {Gardiol}, D. and {Gebran}, M. and {Gomboc}, A. and {G{\'o}mez}, A. and {Grux}, E. and {Gueguen}, A. and {Heyrovsky}, A. and {Hoar}, J. and {Iannicola}, G. and {Isasi Parache}, Y. and {Janotto}, A. -M. and {Joliet}, E. and {Jonckheere}, A. and {Keil}, R. and {Kim}, D. -W. and {Klagyivik}, P. and {Klar}, J. and {Knude}, J. and {Kochukhov}, O. and {Kolka}, I. and {Kos}, J. and {Kutka}, A. and {Lainey}, V. and {LeBouquin}, D. and {Liu}, C. and {Loreggia}, D. and {Makarov}, V.~V. and {Marseille}, M.~G. and {Martayan}, C. and {Martinez-Rubi}, O. and {Massart}, B. and {Meynadier}, F. and {Mignot}, S. and {Munari}, U. and {Nguyen}, A. -T. and {Nordlander}, T. and {Ocvirk}, P. and {O'Flaherty}, K.~S. and {Olias Sanz}, A. and {Ortiz}, P. and {Osorio}, J. and {Oszkiewicz}, D. and {Ouzounis}, A. and {Palmer}, M. and {Park}, P. and {Pasquato}, E. and {Peltzer}, C. and {Peralta}, J. and {P{\'e}turaud}, F. and {Pieniluoma}, T. and {Pigozzi}, E. and {Poels}, J. and {Prat}, G. and {Prod'homme}, T. and {Raison}, F. and {Rebordao}, J.~M. and {Risquez}, D. and {Rocca-Volmerange}, B. and {Rosen}, S. and {Ruiz-Fuertes}, M.~I. and {Russo}, F. and {Sembay}, S. and {Serraller Vizcaino}, I. and {Short}, A. and {Siebert}, A. and {Silva}, H. and {Sinachopoulos}, D. and {Slezak}, E. and {Soffel}, M. and {Sosnowska}, D. and {Strai{\v{z}}ys}, V. and {ter Linden}, M. and {Terrell}, D. and {Theil}, S. and {Tiede}, C. and {Troisi}, L. and {Tsalmantza}, P. and {Tur}, D. and {Vaccari}, M. and {Vachier}, F. and {Valles}, P. and {Van Hamme}, W. and {Veltz}, L. and {Virtanen}, J. and {Wallut}, J. -M. and {Wichmann}, R. and {Wilkinson}, M.~I. and {Ziaeepour}, H. and {Zschocke}, S.},
        title = "{The Gaia mission}",
      journal = {\aap},
         year = 2016,
        month = nov,
       volume = {595},
          eid = {A1},
        pages = {A1},
          doi = {10.1051/0004-6361/201629272},
archivePrefix = {arXiv},
       eprint = {1609.04153},
 primaryClass = {astro-ph.IM},
       adsurl = {https://ui.adsabs.harvard.edu/abs/2016A&A...595A...1G}
}

@INPROCEEDINGS{1989Capaccioli,
       author = {{Capaccioli}, Massimo},
        title = "{Photometry of early-type galaxies and the r$^{1/4}$ law.}",
    booktitle = {World of Galaxies (Le Monde des Galaxies)},
         year = 1989,
       editor = {{Corwin}, Harold G., Jr. and {Bottinelli}, Lucette},
        month = jan,
        pages = {208-227},
       adsurl = {https://ui.adsabs.harvard.edu/abs/1989woga.conf..208C}
}

@article{Stark2018,
    author = {Stark, David V and Bundy, Kevin A and Westfall, Kyle and Bershady, Matt and Weijmans, Anne-Marie and Masters, Karen L and Kruk, Sandor and Brinchmann, Jarle and Soler, Juan and Abraham, Roberto and Cheung, Edmond and Bizyaev, Dmitry and Drory, Niv and Lopes, Alexandre Roman and Law, David R},
    title = "{SDSS-IV MaNGA: characterizing non-axisymmetric motions in galaxy velocity fields using the Radon transform}",
    journal = {MNRAS},
    volume = {480},
    number = {2},
    pages = {2217-2235},
    year = {2018},
    month = {07},
    issn = {0035-8711},
    doi = {10.1093/mnras/sty1991},
    url = {https://doi.org/10.1093/mnras/sty1991},
    eprint = {https://academic.oup.com/mnras/article-pdf/480/2/2217/25442724/sty1991.pdf},
}

@article{LANZAVECCHIA1999152,
title = {Fast and Accurate Three-Dimensional Reconstruction from Projections with Random Orientations via Radon Transforms},
journal = {Journal of Structural Biology},
volume = {128},
number = {2},
pages = {152-164},
year = {1999},
issn = {1047-8477},
doi = {https://doi.org/10.1006/jsbi.1999.4185},
url = {https://www.sciencedirect.com/science/article/pii/S1047847799941850},
author = {Salvatore Lanzavecchia and Pier Luigi Bellon and Michael Radermacher}
}

@article{Starck2003,
	author = {{Starck, J. L.} and {Donoho, D. L.} and {Cand\`es, E. J.}},
	title = {Astronomical image representation by the curvelet transform},
	DOI= "10.1051/0004-6361:20021571",
	url= "https://doi.org/10.1051/0004-6361:20021571",
	journal = {A\&A},
	year = 2003,
	volume = 398,
	number = 2,
	pages = "785-800",
}

@INPROCEEDINGS{2005Taylor,
       author = {{Taylor}, M.~B.},
        title = "{TOPCAT \& STIL: Starlink Table/VOTable Processing Software}",
    booktitle = {Astronomical Data Analysis Software and Systems XIV},
         year = 2005,
       editor = {{Shopbell}, P. and {Britton}, M. and {Ebert}, R.},
       series = {Astronomical Society of the Pacific Conference Series},
       volume = {347},
        month = dec,
        pages = {29},
       adsurl = {https://ui.adsabs.harvard.edu/abs/2005ASPC..347...29T}
}

@MISC{2013Cutri,
       author = {{Cutri}, R.~M. and {Wright}, E.~L. and {Conrow}, T. and {Fowler}, J.~W. and {Eisenhardt}, P.~R.~M. and {Grillmair}, C. and {Kirkpatrick}, J.~D. and {Masci}, F. and {McCallon}, H.~L. and {Wheelock}, S.~L. and {Fajardo-Acosta}, S. and {Yan}, L. and {Benford}, D. and {Harbut}, M. and {Jarrett}, T. and {Lake}, S. and {Leisawitz}, D. and {Ressler}, M.~E. and {Stanford}, S.~A. and {Tsai}, C.~W. and {Liu}, F. and {Helou}, G. and {Mainzer}, A. and {Gettings}, D. and {Gonzalez}, A. and {Hoffman}, D. and {Marsh}, K.~A. and {Padgett}, D. and {Skrutskie}, M.~F. and {Beck}, R.~P. and {Papin}, M. and {Wittman}, M.},
        title = "{Explanatory Supplement to the AllWISE Data Release Products}",
 howpublished = {Explanatory Supplement to the AllWISE Data Release Products},
         year = 2013,
        month = nov,
        pages = {1},
       adsurl = {https://ui.adsabs.harvard.edu/abs/2013wise.rept....1C}
}

\begin{appendix} 
\section{ADQL queries}
\subsection{Queries on the quasar catalogue}\label{ADQL}
1- The following query returns the list of {\tt source\_id} of all the quasars having a host galaxy detected by \gaia. It selects 167\,880 sources.

{\small
\begin{verbatim}
SELECT source_id 
FROM gaiadr4.qso_candidates
WHERE host_galaxy_detected='true'
\end{verbatim}
}

2- The following query returns the list of {\tt source\_id} of the quasars that have a host galaxy detected by \gaia with no morphological profile published. It selects 48\,631 sources. 

{\small
\begin{verbatim}
SELECT source_id 
FROM gaiadr3.qso_candidates
WHERE host_galaxy_detected='true' 
        AND  host_galaxy_flag = 5 
\end{verbatim}
}

3- The following query returns the list of {\tt source\_id} of all the quasars measured that have no host galaxy detected by \gaia. It selects 1\,031\,607 sources.

{\small
\begin{verbatim}
SELECT source_id 
FROM gaiadr3.qso_candidates
WHERE host_galaxy_detected='false'
AND  host_galaxy_flag < 6 
\end{verbatim}
}

4- The following query returns the list of {\tt source\_id} of all the quasars belonging to the ICRF2 catalogue that were processed by our pipeline and produced results.

{\small
\begin{verbatim}
SELECT source_id 
FROM gaiadr4.qso_catalogue_name
WHERE catalogue_id=2
\end{verbatim}
}

\subsection{Queries on the galaxy catalogue}\label{sec:adql_galaxy}
1- The following query returns the list of {\tt source\_id} of galaxies that have a measured effective radius of larger than 2\,000 mas regardless of the profile used. It selects 1\,645\,419 sources.

{\small
\begin{verbatim}
SELECT source_id 
FROM gaiadr4.galaxy_candidates
WHERE  (radius_sersic > 2000 
        OR radius_de_vaucouleurs > 2000
        OR radius_disc_combined > 2000)
\end{verbatim}
}

2- The following query returns the list of {\tt source\_id} of galaxies that have a measured ellipticity larger than 0.7, regardless of the profile used. It selects 13\,790 sources.

{\small
\begin{verbatim}
SELECT source_id 
FROM gaiadr4.galaxy_candidates
WHERE  (ellipticity_sersic > 0.7 
                OR ellipticity_de_vaucouleurs > 0.7
                OR ellipticity_combined > 0.7)
\end{verbatim}
}

3- The following query returns the list of {\tt source\_id} of galaxies with a \sersic elliptical profile reliable. It selects 2\,854\,111 sources.

{\small
\begin{verbatim}
SELECT source_id 
FROM gaiadr4.galaxy_candidates
WHERE flag_sersic < 2 
\end{verbatim}
}

\end{appendix}
\end{document}